\documentclass[preprint,5p,authoryear,twocolumn]{elsarticle}

\usepackage{amssymb}
\usepackage{amsmath}

\usepackage{multirow}
\usepackage{hyperref}
\usepackage{float}
\usepackage{pgfplots}
\pgfplotsset{compat=1.18}

\usepackage{glossaries}
\makenoidxglossaries

\newacronym{un}{U.N.}{United Nations}
\newacronym{uk}{U.K.}{United Kingdom}
\newacronym{ntsb}{NTSB}{National Transportation Safety Board}
\newacronym{nhtsa}{NHTSA}{National Highway Traffic Safety Administration}
\newacronym{bsi}{BSI}{British Standards Institution}
\newacronym{iso}{ISO}{International Organization for Standardization}
\newacronym{avsc}{AVSC}{Automated Vehicle Safety Consortium}
\newacronym{ads}{ADS}{Automated Driving System}
\newacronym{ddt}{DDT}{Dynamic Driving Task}
\newacronym{odd}{ODD}{Operational Design Domain}
\newacronym{gtr}{GTR}{Global Technical Regulation}
\newacronym{abm}{ABM}{Agent-Based Model}
\newacronym{uav}{UAV}{Unmanned Aerial Vehicle}
\newacronym{hfirads}{HF-IRADS}{Human Factors and Interface Requirements for Automated Driving Systems}
\newacronym{bast}{BASt}{Bundesanstalt f\"ur Stra\ss enwesen}
\newacronym{trl}{TRL}{Transport Research Laboratory}
\newacronym{sms}{SMS}{safety management system}
\newacronym{sgo}{SGO}{Standing General Order}
\newacronym{mca}{MCA}{Maritime and Coastguard Agency}
\newacronym{cpuc}{CPUC}{California Public Utilities Commission}
\newacronym{stvfernlv}{StVFernLV}{Stra\ss enverkehr-Fernlenk-Verordnung, Road Traffic Remote Control Ordinance}
\newacronym{afgbv}{AFGBV}{Autonome-Fahrzeuge-Genehmigungs- und -Betriebs-Verordnung, Autonomous Vehicles Approval and Operation Ordinance}
\newacronym{ccr}{CCR}{California Code of Regulations}
\newacronym{atc}{ATC}{Air Traffic Control}
\newacronym{hd}{HD}{high-definition}
\newacronym{rsi}{RSI}{remote support interaction}

\makeatletter
\def\ps@pprintTitle{%
 \let\@oddhead\@empty
 \let\@evenhead\@empty
 \def\@oddfoot{\reset@font\hfil\thepage\hfil}%
 \let\@evenfoot\@oddfoot}
\makeatother

\usepackage[T1]{fontenc}
\usepackage{mathptmx}
\usepackage{bm}

\usepackage{array}
\usepackage{tabularx}
\usepackage{booktabs}
\usepackage{rotating}
\usepackage{microtype}
\usepackage{tikz}
\usepackage{atbegshi}
\makeatletter
\newcommand{\rotatethispage}{\protected@write\@auxout{}{\string\global\string\@namedef{rotpage@\thepage}{}}}
\AtBeginShipout{\global\pdfpageattr{}\@ifundefined{rotpage@\the\c@page}{}{\global\pdfpageattr{/Rotate 270}}}
\makeatother
\usetikzlibrary{arrows.meta,positioning}
\hypersetup{hidelinks}

\makeatletter
\g@addto@macro{\UrlBreaks}{\UrlOrds}
\makeatother

\def\doi#1{\url{https://doi.org/#1}}

\newcommand{\cNone}{\textendash}
\newcommand{\boxsz}{\scriptsize}
\newcommand{\gnn}{{\boxsz$\square\square$}}%
\newcommand{\gpn}{{\boxsz$\blacksquare\square$}}%
\newcommand{\gnr}{{\boxsz$\square\square\!\!\rightarrow$}}%
\newcommand{\gpc}[1]{{\boxsz$\blacksquare\square\!\!\rightarrow$}#1}%
\newcommand{\goos}{{\boxsz$\oslash$}}%

\tikzset{
  fbox/.style  = {draw, rounded corners=2pt, align=center, inner sep=3pt,
                  font=\scriptsize, minimum height=6.5mm},
  fdark/.style = {fbox, fill=black!8},
  fkey/.style  = {fbox, very thick, fill=black!14},
  flite/.style = {fbox, fill=white},
  farr/.style  = {-{Latex[length=1.6mm]}, thin},
  flab/.style  = {font=\scriptsize\itshape, align=center},
  ftiny/.style = {font=\tiny, align=center, inner sep=1pt},
}

\begin{document}

\begin{frontmatter}

\title{A Taxonomy of Remote Support Functions for Passenger Road Vehicle Fleets}

\author[wmg]{Trusna Meher\corref{cor1}}
\ead{trusna.meher@warwick.ac.uk}
\author[wmg]{Soyeon Kim}
\ead{soyeon.kim@warwick.ac.uk}
\author[wmg]{Mariat James Elizebeth}
\ead{mariat.james-elizebeth@warwick.ac.uk}
\author[wmg]{Siddartha Khastgir}
\ead{s.khastgir.1@warwick.ac.uk}
\author[wmg]{Paul Jennings}
\ead{paul.jennings@warwick.ac.uk}

\cortext[cor1]{Corresponding author}

\affiliation[wmg]{organization={Warwick Manufacturing Group (WMG), University of Warwick},
            addressline={6 Lord Bhattacharyya Way},
            city={Coventry},
            postcode={CV4 7AL},
            country={United Kingdom}}

\begin{abstract}
Remote humans in passenger-vehicle fleets perform safety-relevant functions that standards and regulations name and bound inconsistently. This paper derives a taxonomy of remote support functions by asking three questions of each documented situation in which a remote human is engaged: what the remote agent does, upon whom or what the behaviour acts, and by what means it reaches them. The questions are applied to an inventory of 38 such situations, of which 37 fall within the declared scope (human agents supporting a commercial passenger-fleet operation as it runs, through remote perception). The resulting taxonomy comprises i) five classes of remote support function (monitoring, advisory, coordination, fleet management and remote driving), ii) sub-classes within each class, formed by a stated principle, iii) seven boundary rules that decide which of two neighbouring classes a case belongs to, iv) an eleven-relation interaction layer recording how work passes between classes, and v) for each class, a name for the work and a name for the agent who performs it, assigned under naming rules declared in advance. Explicit distinctness, falsification, and scoping rules make the classification auditable and extensible. Illustrative applications show how qualifications, training, records and empirical reporting could be specified for each function.
\end{abstract}


\end{frontmatter}

\section{Introduction}
\label{sec:introduction}

On 12 January 2026, an unoccupied Waymo vehicle in Austin, Texas, USA, drove past a school bus that had stopped on the opposite side of an undivided road to pick up students, its red lights flashing and stop arms extended, although Texas law requires traffic from either direction to stop for such a bus~\citep{texas545066}. The vehicle had first stopped and asked remote assistance whether this was a school bus with active signals; it proceeded after a remote agent in Novi, Michigan, answered ``No''~\citep{ntsbHWY26FH007}. While the \gls{ntsb} investigation remains open, the incident illustrates a broader problem: remote humans in automated passenger fleets perform safety-relevant functions whose names, boundaries, and qualification requirements remain inconsistent; therefore, it cannot be established whether or not that person was qualified to make that judgement. A 2026 U.S. Senate investigation of seven automated-vehicle companies likewise found limited disclosure and a patchwork of practices~\citep{markey2026remote}, and the responses of the five passenger-fleet operators among them, which fall within this paper's scope, name comparable work differently~\citep{markey2026responses}. Therefore, this paper derives a function-based taxonomy for remote support in passenger road-vehicle fleets to address this inconsistency.
\begin{sidewaystable*}[p]
\caption{Names of remote support functions across twenty-two primary sources in four categories. The word ``remote'' is dropped from generic role labels and symbols (given below) are used to represent repetitive patterns to save space. Bracketed letters give the class of this paper's classification (M Monitoring, A Advisory, C Coordination, F Fleet Management, D Driving): in the header, the class to which each \acrshort{avsc} function maps; in a cell, the single class to which that source's term translates. Terms spanning more than one class are listed in Table~\ref{tab:mapping}. Abbreviations: \acrshort{ads}, Automated Driving System; \acrshort{gtr}, Global Technical Regulation; \acrshort{nhtsa}, National Highway Traffic Safety Administration; \acrshort{stvfernlv}, German Road Traffic Remote Control Ordinance; \acrshort{trl}, Transport Research Laboratory; \acrshort{uk}, United Kingdom; \acrshort{un}, United Nations.}
\label{tab:names}
\rotatethispage
\centering
\fontsize{6.5}{7.5}\selectfont
\renewcommand{\arraystretch}{1.05}
\setlength{\tabcolsep}{2.5pt}
\begin{tabular}{@{}>{\raggedleft\arraybackslash}p{0.05\textheight}@{\hspace{4pt}}
                  >{\raggedright\arraybackslash}p{0.1\textheight}@{\hspace{14pt}}
                  >{\raggedleft\arraybackslash}p{0.05\textheight}@{\hspace{6pt}}
                  >{\raggedright\arraybackslash}p{0.15\textheight}@{\hspace{12pt}}
                  >{\raggedleft\arraybackslash}p{0.048\textheight}@{\hspace{6pt}}
                  >{\raggedright\arraybackslash}p{0.2\textheight}@{\hspace{12pt}}
                  >{\raggedleft\arraybackslash}p{0.024\textheight}@{\hspace{4pt}}
                  >{\raggedright\arraybackslash}p{0.113\textheight}@{}}
{[}role name{]} & performed, named & \gnn & not performed, not named & \gnr & not performed; named elsewhere & \goos & acknowledged, out of scope \\
\gpn & performed, not named & \gpc{$X$} & performed; collapsed under $X$ & \cNone & source silent (does not address this function) & & \\
\end{tabular}
\setlength{\tabcolsep}{4pt}
\par\vspace{14pt}\par\noindent
\begin{tabular}{@{}>{\raggedright\arraybackslash}p{0.170\textheight}
                  >{\raggedright\arraybackslash}p{0.108\textheight}
                  >{\raggedright\arraybackslash}p{0.115\textheight}
                  >{\raggedright\arraybackslash}p{0.108\textheight}
                  >{\raggedright\arraybackslash}p{0.095\textheight}
                  >{\raggedright\arraybackslash}p{0.099\textheight}
                  >{\raggedright\arraybackslash}p{0.096\textheight}
                  >{\raggedright\arraybackslash}p{0.108\textheight}@{}}
\toprule
 & \multicolumn{7}{c}{\textbf{Seven functions enumerated by \acrshort{avsc}-I-04-2023}~\citep{avsc2023ra}} \\
\cmidrule(l){2-8}
\textbf{Source} & \textbf{Remote Driving} [D] & \textbf{Remote Monitoring} [M] & \textbf{Remote Assistance} [A] & \textbf{Customer support} [C] & \textbf{Authorities interaction} [C] & \textbf{Other road users support} [C] & \textbf{Dispatching} [F] \\
\midrule
\multicolumn{8}{@{}l}{\emph{Standards and best practice}}\\
SAE J3016 & driver [D] & \gnn\ (monitoring is a driver activity) & assistant [A] & \gpn & \gpn & \cNone & driverless operation dispatcher [F] \\
\acrshort{iso}~22737 & \cNone & \gpc{dispatcher} & dispatcher & \cNone & \cNone & \cNone & dispatcher \\
\acrshort{iso}~7856 & driver [D] & \gpc{driver or assistance} & assistance & \cNone & \cNone & \cNone & \goos \\
\acrshort{avsc}-I-01-2024 & \gpn\ (footnote only) & \cNone & \gpn\ (footnote only) & fleet operator & fleet operator & \cNone & fleet operator \\
\acrshort{bsi} Flex 1886 & driving & monitoring[M] (incl.\ passenger safety) & assistance & \gpc{assistance} & \gpc{assistance} & \cNone & \cNone \\
\midrule
\multicolumn{8}{@{}l}{\emph{Regulations}}\\
\acrshort{stvfernlv}~\citep{germany2025stvfernlv} & driver (qualified) & \cNone & \cNone & \gpn\ (syllabus) & \gpn\ (syllabus) & \gpn\ (syllabus) & \cNone \\
Japan Road Traffic Act~\citep{japan2022road, japan1960rta} & \cNone & Specified Automated Operation (SAO) supervisor & \cNone & \cNone & \gpc{SAO supervisor} & \cNone & \cNone \\
China$^{\rm a}$ & remote safety officer & platform safety monitoring personnel & \cNone & \cNone & \gpc{platform safety monitoring personnel} & \cNone & \cNone \\
\cite{california2026av} & remote driver [D] & \gpn\ (vehicle and link status) & remote assistant [A] & customer support [C] & \gpc{remote operations support} (first responder plan) & \cNone & dispatching [F] \\
\acrshort{uk} AV Act 2024~\citep{uk2024avact} & \cNone{} (separate advice~\citep{lawcom2023remote}) & \gpn\ (oversight) & \gpn\ (oversight) & \cNone & \cNone & \cNone & no-user-in-charge operator \\
EU 2022/1426~\citep{eu2022typeapproval} & prohibited & \gpn\ (recipient of failure signals) & intervention operator [A] & \cNone & \cNone & \cNone & \cNone \\
\acrshort{un} \acrshort{gtr} on \acrshort{ads}~\citep{unece2026global} & \cNone & \gpn\ (undefined) & \gpn\ (undefined) & \cNone & road-safety agent (external) & \cNone & \gpn\ termination [F] (an act, not a person) \\
\midrule
\multicolumn{8}{@{}l}{\emph{Passenger-fleet operators (\cite{markey2026responses} and operator protocols)}}\\
Waymo~\citep{waymo_jaguar} & \gnn & \gpn & Remote Assistance & \cNone & Event Response [C] & \cNone & \cNone \\
Zoox~\citep{zoox2026leip, nhtsa2026operational} & disclaimed but performed (\acrshort{nhtsa}-classified) & operator & TeleGuidance tactician & Zoox Support & operator & operator & \gpn \\
Tesla~\citep{nhtsa2025information} & \gpc{assistance operator} & \gnr\ help-request queue (reactive) & assistance operator & assistance operator & \cNone & \cNone & \cNone \\
Motional & \gnn & \gnn & Remote Vehicle Assistance agent & \gnn & \cNone & \cNone & \cNone \\
May Mobility & \gnn & \gnn & Remote Assistance Agent & \cNone & \cNone & \cNone & \cNone \\
\midrule
\multicolumn{8}{@{}l}{\emph{Research}}\\
\cite{hfirads2020} & operation & \gpc{assistance} & management (also reaches full control) & \gpc{assistance} & \gpc{assistance} & \gpc{assistance} & \cNone \\
\acrshort{trl} PPR1012~\citep{kalaiyarasan2021remote} & driving (emergency intervention [A] kept separate) & monitoring [M] & vehicle assistance [A] & \gpc{operation} & \cNone & \cNone & \gpn \\
Bogdoll \emph{et al.}~\citeyearpar{bogdoll2022taxonomy} & driver [D] & observer [M] & assistant [A] & management & \cNone & \cNone & \gpc{management} \\
Parr \emph{et al.}~\citeyearpar{parr2024investigating} & driving & monitoring & management & assistance & \gpc{assistance} & \cNone & \gpc{management} \\
Wolf \emph{et al.}~\citeyearpar{wolf2025control} & driving & monitoring (split between roles) & assistance & communication [C] & \gpc{communication} & \gpc{communication} & fleet management [F] \\
\bottomrule
\end{tabular}
\par\vspace{3pt}\par\noindent{\fontsize{6.5}{7.5}\selectfont $^{\rm a}$\emph{remote safety officer}: \citet{mot2023guidelines}, \S\,VI, and \citet{wuhan2024icv}; \emph{platform safety monitoring personnel}: \citet{beijing2024av}, Art.~37.}
\end{sidewaystable*}

\subsection{Literature Summary}
\label{subsec:litsummary}

The state-of-the-art literature related to remote support functions can be broadly categorised into the following four categories: i) standards and best practices, such as those of the \gls{iso} and the \gls{bsi}, ii) regulations and regulatory disclosures, iii) the operators' own disclosures, and iv) the academic research literature. Table~\ref{tab:names} compares twenty-two primary sources against the seven remote support functions enumerated by the \gls{avsc}~\citep{avsc2023ra}. This enumeration is adopted as the comparison frame because it was the finest published breakdown available at the time of writing and was produced by an industry consortium. The research rows of Table~\ref{tab:names} are a representative selection rather than an exhaustive survey; further studies~\citep{schwindt2023will, brecht2024evaluation, cornet2024remote} are included in the derivation and in the situation inventory (supplementary sheet S1).

Five major gaps have been identified in the surveyed literature. First, there is no consistent definition of \emph{remote} itself. Four definitions are in use:
\begin{enumerate}
\item \emph{perceptual}, relying on external aids (other than corrective spectacles) to see safety-critical elements of the driving environment~\citep{bsi1886remote, bsi1890cam, lawcom2023remote};
\item \emph{positional}, performed by a person located outside the vehicle~\citep{iso7856rslsads, germany2025stvfernlv, eu2022typeapproval};
\item \emph{access to the driving controls}, irrespective of where the person is located, provided they cannot operate the controls directly~\citep{sae3016taxonomy, california2026av, nhtsa2026operational};
\item the \emph{connection medium}, any link other than a hard-wired one~\citep{kalaiyarasan2021remote}.
\end{enumerate}

Second, terminology converges on three names -- \emph{remote driving}, \emph{remote monitoring} and \emph{remote assistance} -- covering three of the seven \gls{avsc} functions; the remaining four functions are inconsistently named or grouped. Third, despite the convergence in name, the same term can denote different work or be assigned to different roles across sources~\citep{sae3016taxonomy,iso7856rslsads,bsi1886remote,bogdoll2022taxonomy,parr2024investigating,wolf2025control}. Table~\ref{tab:names} makes this gap visually apparent: the \gpn\ and \gpc{$X$} cells (performed but not named; performed but collapsed under another term $X$) recur across nearly every source and category. The instability runs within a single operator too, not just across sources: Waymo's own 2024 blog names \emph{Fleet Response}~\citep{waymo2024fleetresponse} as an event-driven, vehicle-facing role, while its 2026 Senate response calls the same role \emph{Remote Assistance}~\citep{markey2026responses}. Fourth, existing schemes are organised around the driving task alone, and therefore leave out the trip-related work that never touches the \gls{ddt}, such as customer support, interaction with authorities, support of other road users and dispatching. This explains why the four remaining \gls{avsc} functions are inconsistently named or classified~\citep{sae3016taxonomy, bogdoll2022taxonomy, kalaiyarasan2021remote, brecht2024evaluation}. Fifth, existing classifications are generally proposed rather than derived from declared criteria; they do not jointly state scope, a distinctness rule, a falsification criterion, and rules for work transfer between functions~\citep{bogdoll2022taxonomy, parr2024investigating, wolf2025control, kalaiyarasan2021remote, amador2022survey, majstorovic2022survey, shi2026towards, kettwich2022helping, schrank2024human, bsi1887hf, schwindt2023will}.

Together, these gaps leave remote support without a shared unit of work to which a qualification, a requirement, a data field or a finding could attach. Four practical consequences follow. First, qualification rules attach to roles that each jurisdiction bounds differently: the technical supervisor under the \gls{afgbv}~\citep{germany2022afgbv}, the remote assistant in California~\citep{california2026av} and the remote supervisor of Level~4 operation in Japan~\citep{japan1960rta} each cover a different bundle of work; a qualification held in one jurisdiction therefore does not state which work it covers in another, and work outside these roles and remote driving carries no qualification requirement at all. Second, binding numerical timing requirements exist for only two functions, a latency ceiling for remote driving~\citep{germany2025stvfernlv} and a 30-second answer time for calls from emergency response officials in California~\citep{california2026av}; among standards, \gls{iso}~7856 sets communication-performance figures for monitoring, assistance and driving, but only for low-speed automated driving systems on predefined routes~\citep{iso7856rslsads}. Third, reporting and recording schemas record remote human input as one undifferentiated field; the only partial exceptions are California's immobilization report, which separates a move commanded by a remote assistant from one driven by a remote driver, and \gls{iso}~7856, which stores remote-assistance and remote-driving messages separately for low-speed systems~\citep{unece2026global, nhtsa2021standing, nhtsa2025information, california2026av, iso7856rslsads}. Fourth, findings about ``the remote operator'' rarely state which function was performed; therefore, results are not comparable across studies~\citep{scanlon2025rave, mutzenich2021updating, schrank2024human}. The road vehicle domain supplies no such unit; therefore, this paper turns to adjacent safety-critical transport domains for precedent~\citep{nehme2006uav, nehme2007operator, ohara2012nureg, icao2022progressive, caa2024air}.

\subsection{Scope}
\label{subsec:scope}

The classification has to state what it covers before it can be tested, since the scoping rule of Section~\ref{subsec:distinctness} refers back to these decisions. The following scope decisions are taken: on the service and vehicles covered (Section~\ref{subsec:scope_vehicle}), the kind of agent (Section~\ref{subsec:scope_agent}) and the meaning of remote (Section~\ref{subsec:scope_remote}).

\subsubsection{Vehicle type and automation-agnosticism}
\label{subsec:scope_vehicle}
The taxonomy is confined to commercial passenger-vehicle fleet operations and applies across all levels of driving automation. It is independent of the level of automation for two reasons. First, remote support predates automated driving: conventional vehicle services and fleets have long used remote dispatch, emergency assistance and bounded vehicle intervention at SAE Level~0 (no driving automation)~\citep{onstar_sva,mansell1993vehicle}. These functions went unclassified because the safety of the trip still rested on the person behind the wheel. Automation moved them into the real-time safety path and added one new kind of work, in which the entity requesting help is the driving system itself. The family of functions addressed in this paper is therefore older, and more stable, than the automation wave that exposed it, and no part of the classification that follows is defined in terms of vehicle automation. Second, driving-automation levels are defined over the \gls{ddt}, which excludes strategic functions such as trip scheduling and the selection of destinations and waypoints~\citep{sae3016taxonomy,michon1985critical}; indexing remote work to those levels would therefore omit non-\gls{ddt} functions. The scope of this work is therefore not defined by vehicle type, but rather by the type of mobility service: commercial passenger fleets. Goods vehicles, delivery robots, and industrial haulage are excluded: their situations, staffing patterns, and regulations differ enough to warrant a separate derivation.

\subsubsection{Agent type}
\label{subsec:scope_agent}
The agents considered are human. Machine allocation of the same work is left for future study. The vocabulary developed here is expected to remain useful for describing what such agents do; however, the classes and boundaries themselves would need to be re-derived since the demands of a machine performing a function differ from those of a human performing it.

\subsubsection{\texorpdfstring{Definition of remote}{Definition of remote}}
\label{subsec:scope_remote}
Of the four definitions of remote in use (Section~\ref{subsec:litsummary}), this paper adopts the perceptual one~\citep{bsi1886remote, bsi1890cam}, because the perceptual and latency constraints that shape every remote support function follow from mediated perception; on-site operation with direct perception is therefore outside scope. Throughout this paper, \emph{remote support} denotes the in-scope family of work, and \emph{remote support agent} denotes the human performing it.

\subsection{Research Questions and Contribution}
\label{subsec:contribution}

The five gaps identified in the literature (Section~\ref{subsec:litsummary}) lead to two research questions:

\begin{description}
\item[\textbf{RQ1}] What distinct remote support functions exist in commercial passenger-fleet operations, and can they be classified from criteria declared in advance that make no reference to the level of driving automation?
\item[\textbf{RQ2}] Does the classification accommodate the situations collected for this study, and how do work and decision authority transfer between the functions it identifies?
\end{description}

\begin{figure}[!tp]
\centering
\begin{tikzpicture}[
  x=1mm, y=1mm, font=\scriptsize,
  fname/.style = {align=left, text width=30mm, anchor=west},
  sub/.style   = {align=left, text width=22mm, anchor=west},
  hdr/.style   = {font=\scriptsize\bfseries, anchor=west},
  nd/.style    = {circle, draw, thick, minimum size=5mm, inner sep=0pt,
                 font=\scriptsize\bfseries, fill=white},
  arc/.style   = {-{Latex[length=1.2mm]}, semithick, black!55},
  arcb/.style  = {{Latex[length=1.2mm]}-{Latex[length=1.2mm]}, semithick, black!55},
  arcu/.style  = {semithick, black!55},
  num/.style   = {font=\scriptsize\bfseries, inner sep=0.6pt, fill=white, text=black!70},
]
\def\rA{0}\def\rB{-12}\def\rC{-24}\def\rD{-36}\def\rE{-48}
\def\cF{3.5}\def\cS{35}\def\cR{65}

\node[hdr] at (-3,7)  {Class};
\node[hdr] at (\cF+5,7) {Function / agent role};
\node[hdr] at (\cS,7) {Sub-classes};
\node[hdr] at (\cR-4,7) {Interactions};
\draw[black!50] (-3,4.6) -- (84,4.6);
\draw[black!50] (-3,-54) -- (84,-54);

\foreach \y/\L/\N/\S in {
 \rA/M/{\textbf{Remote Monitoring}\\\emph{Remote Monitoring Agent}}/{1.~Operational\\2.~Occupant},
 \rB/A/{\textbf{Remote Advisory}\\\emph{Remote Advisory Agent}}/{1.~Recommendation\\2.~Authorisation and command},
 \rC/C/{\textbf{Remote Coordination}\\\emph{Remote Coordination Agent}}/{1.~Occupant\\2.~Authority\\3.~Road user},
 \rD/F/{\textbf{Remote Fleet Management}\\\emph{Remote Fleet Management Agent}}/{\emph{none} -- the class is flat},
 \rE/D/{\textbf{Remote Driving}\\\emph{Remote Driving Agent}}/{1.~Full\\2.~Partial\\3.~Bounded}}
{
  \node[nd] at (0,\y) {\L};
  \node[fname] at (\cF,\y) {\N};
  \node[sub] at (\cS,\y) {\S};
  \draw[black!15, very thin] (-3,\y-6) -- (84,\y-6);
}

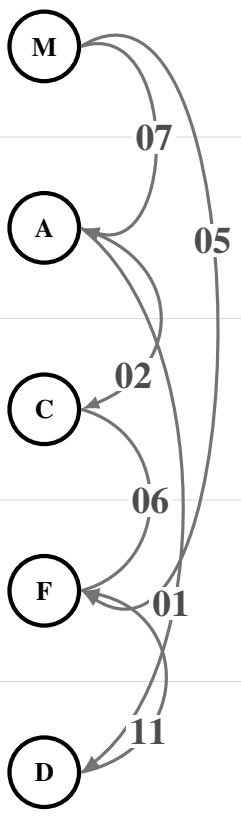
\foreach \y/\L in {\rA/nA,\rB/nB,\rC/nC,\rD/nD,\rE/nE}
  {\node[nd, minimum size=4.6mm] (\L) at (\cR,\y) {};}
\node[font=\tiny\bfseries] at (\cR,\rA){M}; \node[font=\tiny\bfseries] at (\cR,\rB){A};
\node[font=\tiny\bfseries] at (\cR,\rC){C}; \node[font=\tiny\bfseries] at (\cR,\rD){F};
\node[font=\tiny\bfseries] at (\cR,\rE){D};

\draw[arc]  (nA.east) to[out=18,in=-18,looseness=1.45] node[num]{07} (nB.east);
\draw[arcb] (nB.east) to[out=-22,in=22,looseness=1.55] node[num,pos=.78]{02} (nC.east);
\draw[arc]  (nA.east) to[out=32,in=-32,looseness=1.00] node[num,pos=.42]{05} (nD.east);
\draw[arc]  (nB.east) to[out=-38,in=38,looseness=.80]  node[num,pos=.66]{01} (nE.east);
\draw[arcu] (nC.east) to[out=-15,in=15,looseness=1.35] node[num]{06} (nD.east);
\draw[arc] (nE.east) to[out=12,in=-12,looseness=1.6] node[num,pos=.28]{11} (nD.east);
\end{tikzpicture}

\vspace{1mm}
{\scriptsize\setlength{\tabcolsep}{2pt}
\begin{tabular}{@{}lll@{\hspace{3mm}}lll@{}}
\multicolumn{6}{@{}l}{\textbf{Between classes} (drawn above)} \\[1pt]
\textbf{01} & Escalation & A$\rightarrow$D & \textbf{02} & Referral & C$\leftrightarrow$A, C$\rightarrow$D \\
\textbf{05} & Gatekeeping & M$\rightarrow$F & \textbf{06} & Co-activation & C$+$F \\
\textbf{07} & Watch-to-action & M$\rightarrow$A, C, F & \textbf{11} & Recovery & A, D$\rightarrow$F \\[3pt]
\multicolumn{6}{@{}l}{\textbf{Across the boundary of the scheme}} \\[1pt]
\textbf{03} & Handback & D$\rightarrow$automation & \textbf{04} & Notification & M, C, F$\rightarrow$\acrshort{sms} \\
\textbf{08} & Learning & \acrshort{sms}$\rightarrow$M, A & \textbf{09} & Vehicle-initiated & automation$\rightarrow$A, C, D \\
\textbf{10} & Externally initiated & people$\rightarrow$A, C & & & \\
\end{tabular}}

\caption{Summary of the derived taxonomy. Each row gives one function class, its function name and agent role name, and its sub-classes. The panel on the right shows the six interaction relations that link classes, one arc for each, with their full origins and destinations given in the legend; the remaining five relations cross the boundary of the scheme and are listed below (\acrshort{sms}: safety management system).}
\label{fig:summary}
\end{figure}

To answer these questions, the derivation draws on three foundations, which are outside road transport: i) the operator-function taxonomy tradition for \gls{uav} missions~\citep{nehme2006uav, nehme2007operator}, ii) the structural description of an \gls{abm}, which supplies the three questions used in place of a mission hierarchy~\citep{macal2010tutorial, wooldridge1995intelligent}, and iii) the licence-with-ratings structure of \gls{atc}~\citep{icao2022progressive, caa2024air}. This paper makes four contributions, visualised in Figure~\ref{fig:summary} and summarised below:

\begin{enumerate}
\item a taxonomy of five remote support functions for commercial passenger fleets with sub-classes formed by a stated principle.
\item a reproducible derivation procedure resting on three questions fixed before the analysis.
\item seven boundary rules deciding which of two neighbouring classes a case belongs to, and an eleven-relation interaction layer recording how work and decision authority pass between them.
\item a paired nomenclature naming each function and each agent.
\end{enumerate}

Here, \emph{taxonomy} denotes the complete apparatus: i) the principles by which classes are formed (\emph{method}), ii) the classes those principles yield (\emph{classification}), and iii) the names attached to them (\emph{nomenclature}). The classification is built for four kinds of reader, each needing a unit to which something can be attached: i) a regulator, a qualification, ii) a training provider, a curriculum, iii) an engineer, a recording schema and a communication requirement, and iv) a researcher, a unified reporting scheme.

In what follows, Section~\ref{sec:method} states the derivation procedure and reports the survey that feeds it. Section~\ref{sec:classification} presents the five classes, their sub-classes, the boundary rules that separate them, and the interaction layer that records how work transfers between them. Section~\ref{sec:nomenclature} gives the paired nomenclature and maps it onto existing usage. Section~\ref{sec:applications} works one application for each of the four readers named above. Section~\ref{sec:discussion} discusses the properties and limitations of the classification and proposes future work, and Section~\ref{sec:conclusion} concludes.

\section{Method: Deriving the Taxonomy}
\label{sec:method}

This section sets out the method followed and where this paper departs from it (Section~\ref{subsec:family}), the three questions (Section~\ref{subsec:questions}), the derivation steps (Section~\ref{subsec:steps}), the evidence base (Section~\ref{subsec:evidence}), and the rules that govern the result (Sections~\ref{subsec:distinctness} and~\ref{subsec:naming}).

\subsection{The Source Method and Our Departure from it}
\label{subsec:family}

\citet{nehme2007operator} built a three-level hierarchy of \gls{uav} mission types, from broad types such as intelligence, surveillance and transport down to specific missions such as mapping or target acquisition~\citep{nehme2006uav}. They divided each mission into three phases, planning, management and re-planning, stated the goals of each phase, and derived from those goals the information requirements and the functions that the human must perform, which they call operator functions, for example monitoring the health and status of the vehicle, path-planning supervision, and resource allocation. A comparison of these functions across mission types then showed which of them are common to many missions, in order that decision support and interfaces could be designed once for all of them.

\subsubsection{The tradition followed}

This paper follows the order of that method: a structured decomposition of the work is declared first, and the function categories are read off it rather than proposed and illustrated. That order is what makes a classification auditable, since a disagreement with the results can be traced to the declared structure. The source of that structure, the mission hierarchy, is not adopted, for the reason given in Section~\ref{subsec:why_abm}. The purpose is also broader: the unit of work sought here must carry a qualification, a curriculum, an engineering requirement or a reporting category for the four readers of Section~\ref{subsec:contribution}, an interface requirement being one such engineering requirement.

\subsubsection{Where the tradition does not carry over}
\label{subsec:why_abm}

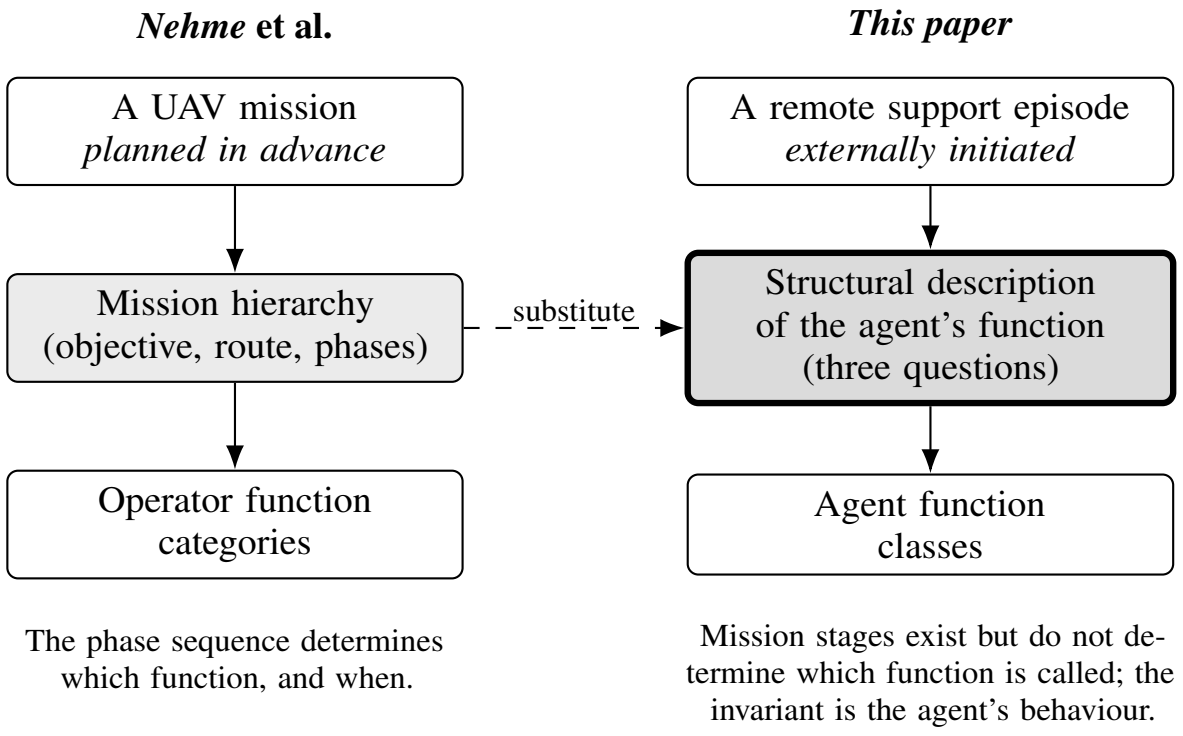
\begin{figure}[!tp]
\centering
\begin{tikzpicture}[x=1mm, y=1mm]
\node[flab]  at (0,0)    (lh) {\textbf{Nehme \emph{et al.}}};
\node[flite, text width=28mm] at (0,-7)  (l1) {A \acrshort{uav} mission\\ \textit{planned in advance}};
\node[fdark, text width=28mm] at (0,-20) (l2) {Mission hierarchy\\ (objective, route, phases)};
\node[flite, text width=28mm] at (0,-33) (l3) {Operator function\\ categories};
\draw[farr] (l1) -- (l2);
\draw[farr] (l2) -- (l3);
\node[ftiny, text width=35mm, font=\fontsize{6}{7}\selectfont] at (0,-42) {The phase sequence determines which function, and when.};
\node[flab]  at (46,0)    (rh) {\textbf{This paper}};
\node[flite, text width=30mm] at (46,-7)  (r1) {A remote support episode\\ \textit{externally initiated}};
\node[fkey,  text width=30mm] at (46,-20) (r2) {Structural description of the agent's function\\ (three questions)};
\node[flite, text width=30mm] at (46,-33) (r3) {Agent function\\ classes};
\draw[farr] (r1) -- (r2);
\draw[farr] (r2) -- (r3);
\node[ftiny, text width=45mm, font=\fontsize{6}{7}\selectfont] at (46,-43) {Mission stages exist but do not determine which function is called; the invariant is the agent's behaviour.};
\draw[farr, dashed] (l2.east) -- node[ftiny, above, midway, font=\fontsize{6}{7}\selectfont] {substitute} (r2.west);
\end{tikzpicture}
\caption{The methodological substitution. Both derivations declare a structure before the analysis and read the function categories off it. They differ in what supplies the structure.}
\label{fig:substitution}
\end{figure}

\citet{nehme2007operator} derive operator functions from a \gls{uav} mission hierarchy, which works because the mission is planned in advance: an objective, a route and a phase sequence determine which function is required and when. Remote support in a passenger fleet cannot be planned in this way. A passenger-fleet operation has a comparable mission structure -- pre-trip and dispatch, the journey, incident response at the scene and post-trip close, with fleet-level governance running alongside -- which also orders the situation inventory of Section~\ref{subsec:steps}; however, the sequence determines neither which function is required nor when. Work arrives when a vehicle, a passenger, an official or a fleet condition initiates it; the same stage may call for any function or none, and the same function recurs at several stages. A decomposition of the mission would therefore yield stages at which support may be needed, not a partition of the support itself. What is constant across an episode is the agent's behaviour: what the remote human does when engaged, upon whom or what it acts, and by what means it reaches them. We substitute this structural description of the agent's function for the mission hierarchy, as Fig.~\ref{fig:substitution} sets out; the substitution preserves what makes the source method auditable, since the structure is still declared before the categories are read off it~\citep{nehme2006uav}.

\subsection{The Three Classification Questions and their Scope}
\label{subsec:questions}

A structural description of an \gls{abm} has three elements: i) agents with their attributes and behaviours, ii) the relationships between them and the methods by which they interact, and iii) the environment in which they act~\citep{macal2010tutorial}. The remote human satisfies the standard conditions for treatment as an agent in the sense of \gls{abm} -- an identifiable, discrete entity that acts autonomously within its responsibility, perceives its situation, and interacts with other agents~\citep{wooldridge1995intelligent}. We borrow the vocabulary and structure of that description; no \gls{abm} is built or simulated. The first two elements supply the three axes of the classification, and the third is set aside:

\begin{description}
  \item[\textbf{Axis 1: behavioural rule}] What does the agent do?
  \item[\textbf{Axis 2: neighbourhood}] Upon whom or what does the behaviour act?
  \item[\textbf{Axis 3: interaction protocol}] By what means does it reach them?
\end{description}

Agent attributes and behaviours give Axis~1. Agent relationships and methods of interaction give Axis~2 and Axis~3. The agents' environment is the element set aside: the operational context in which remote support occurs varies between deployments, and a classification indexed to it would not hold under a system upgrade. Two further properties -- \emph{internal state} (workload, fatigue, situation awareness) and \emph{learning} (how an agent changes across engagements) -- describe the agent rather than its action at engagement, and are set aside for that reason; they are the subject of the human-factors literature on situation awareness and workspace design~\citep{mutzenich2021updating, schrank2024human}, not what a functional classification requires. Axis~1 (behavioural rule) is answered at the level of the type of behaviour throughout the derivation: a work-zone situation and a flooded-road situation both return the same Axis-1 answer, ``\emph{forms a judgement and returns a recommendation}'', because the type of behaviour is the same even where the environment that supplies its content differs. The three axes are therefore answerable from documentary evidence about behaviour and require nothing about the vehicle, the driving task or the level of automation. The three questions also do not ask how far a function is automated, or how work within it divides between human and machine -- the types-and-levels model of Parasuraman \emph{et al.} addresses that question, and presupposes the function is already identified~\citep{parasuraman2000model}. What a machine might take over is a question of allocation within a class, not of which classes exist.

Two properties of the work recur across the inventory and are outside the three questions. \emph{Tiering} is the criticality grade and certification level at which an agent is permitted to work within a class, as in Waymo's tiered advisory pool~\citep{markey2026responses}. \emph{Temporal mode} is whether the work is continuous or triggered, and whether its effect expires with the episode or persists until separately revoked. Both may take any value within any class, and both are therefore recorded in the inventory as attributes, outside the axis count: temporal mode for every situation, and tiering wherever the evidence discloses it. Both are used later: temporal mode separates two pairs of classes (Section~\ref{subsec:boundaries}) and helps type the transfers between classes (Section~\ref{subsec:rsi}), and tiering grades competence within a licence rating (Section~\ref{subsec:app_governance}).

\subsection{Derivation Steps}
\label{subsec:steps}

\begin{figure}[!tp]
\centering
\begin{tikzpicture}[node distance=2mm]
\node[flite, text width=74mm] (ebase) {\textbf{Evidence base}\, --\, standards and best practice, regulations and regulatory disclosures, operators' own disclosures, research literature};
\node[fdark, below=1.6mm of ebase, text width=74mm] (s1) {\textbf{1. Inventory}\, --\, situations requiring remote support, each documented by a source};
\node[fdark, below=1.6mm of s1, text width=74mm] (s2) {\textbf{2. Phase decomposition}\, --\, each situation split into episode phases};
\node[flite, below=3mm of s2, xshift=-29mm, text width=11mm, align=center] (p1) {Initiation};
\node[fkey,  right=2mm of p1, text width=38mm] (p2) {\textbf{Engagement}\, --\, the three questions are answered here};
\node[flite, right=2mm of p2, text width=13mm, align=center] (p3) {Resolution};
\draw[farr] (p1) -- (p2);
\draw[farr] (p2) -- (p3);
\draw[farr] (s2.south) -- (p2.north);
\node[fdark, below=3mm of p2, text width=74mm] (s3) {\textbf{3. Grouping}\, --\, answer Axis 1 (behavioural rule), Axis 2 (neighbourhood) and Axis 3 (interaction protocol), group equal triplets};
\node[fdark, below=5.5mm of s3, text width=74mm] (s4) {\textbf{4. Class formation}\, --\, consolidate groups, name an agent role for each};
\draw[farr] (p2.south) -- (s3.north);
\draw[farr] (s3.south) -- node[ftiny, right=0.8mm, midway] {scoping, distinctness, falsification} (s4.north);
\node[flite, below=3mm of s4, xshift=-19mm, text width=24mm, align=center] (o1) {Function classes and sub-classes};
\node[flite, right=2mm of o1, text width=24mm, align=center] (o2) {Boundary rules};
\draw[farr] (s4.south) -- (o1.north);
\draw[farr] (s4.south) -- (o2.north);
\node[flite, below=2.5mm of o1.south east, anchor=north, text width=50mm, align=center] (o3) {\textbf{Remote support interaction (RSI) layer}\, --\, relations between classes};
\draw[farr, dashed] (p1.west) -- ++(-4mm,0) |- (o3.west);
\draw[farr, dashed] (p3.east) -- ++(4mm,0) |- (o3.east);
\end{tikzpicture}
\caption{The steps of taxonomy derivation. The three classification questions are answered at the engagement phase and yield the classes, their sub-classes and the boundary rules; the initiation and resolution phases carry no question and supply the interaction layer instead.}
\label{fig:pipeline}
\end{figure}
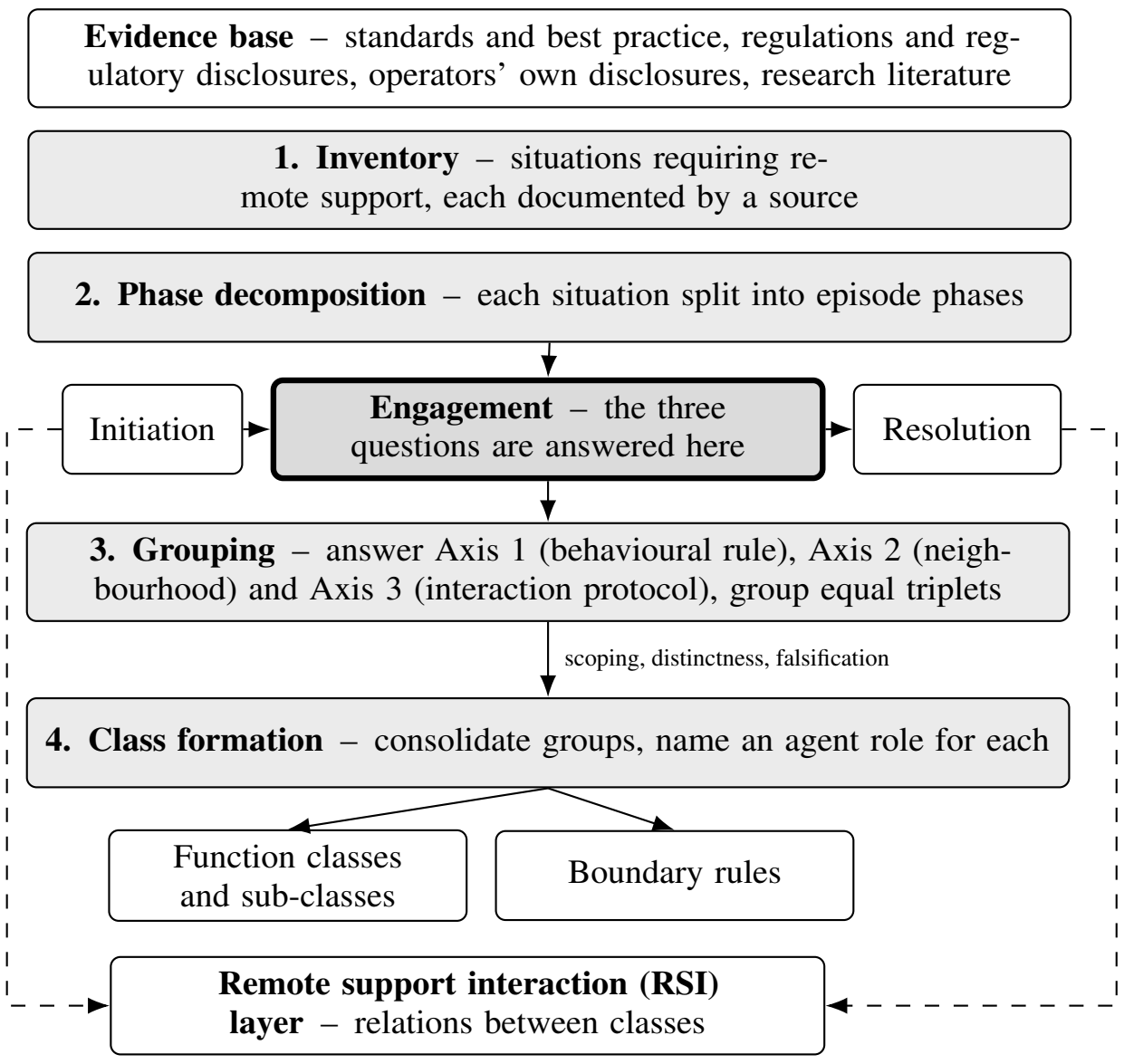

The classification is derived in four steps, shown in Fig.~\ref{fig:pipeline}. It begins from the survey of Section~\ref{subsec:litsummary}, which serves two purposes: it identifies the gaps summarised in Table~\ref{tab:names}, and it forms the \emph{evidence base} from which the in-scope situations requiring remote support are extracted into the inventory.

\emph{1.~Inventory.} A situation enters only if a source documents it. We use \emph{situation} for the circumstance under which a remote human is engaged, reserving \emph{scenario} for its established sense in this domain, a specified sequence of the vehicle's environment and behaviour used to test an \gls{ads} against its \gls{odd}~\citep{bsiso34503odd}. Each situation is written with the umbrella term \emph{remote support agent}, not with the role name its sources use: those names are inconsistent (Section~\ref{subsec:litsummary}), and carrying one into a situation would pre-empt the class that the three questions assign. The inventory is ordered by the stage of the mission at which each situation arises.

\emph{2.~Phase decomposition.} Each situation is decomposed into the phases of a remote support episode, from the condition that initiates it to the condition that closes it.

\emph{3.~Grouping.} The three questions are answered for each situation, and situations returning the same triplet $\langle$behavioural rule, neighbourhood, interaction protocol$\rangle$ are grouped.

\emph{4.~Class formation.} Groups are consolidated into classes under the distinctness rule (Section~\ref{subsec:distinctness}), and each class is given an agent role name.

The questions are answered only at the \emph{engagement} phase, since the phases before and after it vary with tooling and organisation while the behaviour at engagement is the invariant a licence, curriculum or reporting category would name. The full inventory, phase decomposition and axis characterisation are supplied as supplementary material (sheets S1--S3); situations are cited below by inventory number.

\subsection{The Evidence Base}
\label{subsec:evidence}

\subsubsection{Composition and inclusion rule}
The evidence base comprises the four document types of Section~\ref{subsec:litsummary}; operator disclosures divide further into three tiers of decreasing weight -- compelled disclosure (including plans filed with a regulator as a condition of a permit), voluntary but accountable protocols, and promotional material admitted only where it is the sole record of a configuration, and no situation rests on promotional material alone. The Senate report is cited for its own findings~\citep{markey2026remote}, the response letters separately by company for what each states about its own practice~\citep{markey2026responses}. Seven companies responded to the Senate inquiry; the corpus uses the five passenger-fleet operators, Aurora and Nuro falling outside the scope of Section~\ref{subsec:scope}. A jurisdiction is included if one of its binding instruments names or regulates remote support work. An operator is included if its practice is documented in a compelled disclosure or in a voluntary but accountable protocol. The resulting corpus covers North America, Europe and East Asia. Sources were collected to a closing date of 20 August 2026. Single-incident evidence, such as the Cruise LLC settlement filing~\citep{cruise2024settlement}, illustrates specific findings in the method and applications rather than the cross-source comparison of naming in Table~\ref{tab:names}. Where operator and regulatory accounts differ, both are retained rather than reconciled.

\subsubsection{Confidence levels}
Each situation records how directly it is attested. \emph{Validated} situations are documented by a binding instrument, an order, or an operator statement made under regulatory or legislative obligation, including a plan the operator must file with a regulator as a condition of its permit, such as the first responder interaction plan required in California~\citep{california2026av}. \emph{Extrapolated} situations come from observed research, promotional material, or duties that imply but do not describe the work. \emph{Speculative} situations are proposed in research but not observed in deployment. These levels measure attestation, not source reliability.

\subsubsection{Search and languages}
Research papers were identified through Google Scholar. Standards, binding instruments and operator disclosures were located through targeted Google searches, assisted by Gemini, and retrieved from the bodies that publish them. The reference lists of retained documents were followed for further sources. The evidence base spans four languages, English, German, Japanese and Chinese. Instruments are cited in their original language, and their role names are given in English translation in Table~\ref{tab:names}.

\subsection{Scoping, Distinctness, and Falsification}
\label{subsec:distinctness}

Three rules govern when the derivation stops and what becomes of a situation that no class accommodates. They are summarised in Table~\ref{tab:axes} and described below.

\emph{Scoping.} Before any comparison of axis answers, a situation must fall within the scope of the classification. Four criteria define it, the first three declared in Section~\ref{subsec:scope}: i) the agent is human, ii) the work belongs to a commercial passenger-fleet operation, at any level of driving automation, iii) the agent is remote in the perceptual sense, and iv) the situation is remote support of the operation as it runs. The first three determine which situations enter the inventory. The fourth works at the edge of the scheme and is settled by two tests, both of which a situation must pass. Its \emph{object} must be the operation as it runs: a vehicle, the fleet, its capability, or a person the service is dealing with. Its \emph{instrument} must be one of the systems that run the service. These tests therefore exclude three kinds of situations: those directed at the operator's own organisation and personnel, those acting on the record of an episode already closed, and those reaching their object through internal governance or compliance processes. A situation failing any criterion is out of scope: it is recorded as excluded rather than as a sixth class, and plays no part in distinctness or falsification.

Once a situation is in scope, its distance from a class is the number of axes on which they disagree: minimum 0 and maximum 3.

\emph{Distinctness.} Two situations constitute one function when they return the same triplet for $\langle$behavioural rule, neighbourhood, interaction protocol$\rangle$. Where they differ on a single axis they are sub-classes of a common class; where they differ on two or more, the falsification rule applies. This fixes the granularity of the inventory in advance and makes it reproducible. The distinctness rule therefore decides how many classes and sub-classes there are; which of two neighbouring classes a single case belongs to is settled separately, by the boundary rules.

\emph{Falsification.} A situation differing from the nearest class on one axis is a sub-class of it, and the classification extends to accommodate it. A situation differing from every class on two or more axes falls outside the scheme; where such a situation is documented by more than one source in the evidence base, the claim that these classes are sufficient is refuted and a new class is required. The criterion applies to situations outside the derivation set.

\begin{table}[thbp]
\caption{Scoping, then axis agreement as a single measure for distinctness and falsification.}
\label{tab:axes}
\centering
\footnotesize
\renewcommand{\arraystretch}{1.1}
\begin{tabular}{@{}c
                >{\raggedright\arraybackslash}p{0.30\columnwidth}
                >{\raggedright\arraybackslash}p{0.45\columnwidth}@{}}
\toprule
\multicolumn{3}{@{}>{\raggedright\arraybackslash}p{1\columnwidth}@{}}{\emph{Scoping}, applied first, before any axis comparison: a situation outside the scope of Section~\ref{subsec:scope}, or one whose \emph{object} is not the operation as it runs, or whose \emph{instrument} is not one of the systems that run the service, is out of scope and is not counted.} \\
\midrule
\textbf{Axes} & \textbf{Distinctness} & \textbf{Falsification} \\
\textbf{differing} & \emph{situation vs.\ situation} & \emph{situation vs.\ nearest class} \\
\midrule
0 & One function & Already accommodated \\
1 & Sub-classes of a common class & Extends that class as a new sub-class; classification survives \\
2 or 3 & Distinct classes & Not accommodated; if documented by more than one source, a further class is required and sufficiency is refuted \\
\bottomrule
\end{tabular}
\end{table}

Not every difference on a single axis yields a sub-class. A sub-class is formed only where the difference alters what an agent must be trained, tested, or authorised to do; otherwise, the situations remain undivided members of one class. The axis thresholds of Table~\ref{tab:axes} sit between two extremes: a finer threshold yields narrower classes approaching single situations, a coarser one yields classes that no longer separate work requiring different qualifications, and declaring the threshold in advance makes the granularity of the result reproducible.

\subsection{Naming Rules}
\label{subsec:naming}

Names are governed by four rules declared in advance, as the classification criteria are.

\emph{Name the behaviour, not the technology or the interface.} A name referring to the equipment changes whenever the equipment does, while the work stays the same. Therefore, exclude terms built on the communication channel, the workstation or the control centre.

\emph{Admit no level of driving automation into a name.} A name carrying an automation index inherits its incompleteness and would need revising whenever the index changes.

\emph{Distinguish the function from the agent role, and name both.} Most existing usage supplies one or the other: the \gls{un} \gls{gtr} on Automated Driving Systems names remote termination, remote intervention and remote monitoring but defines no human role that performs them~\citep{unece2026global}, while \gls{avsc}-I-01-2024 attaches every duty to an entity~\citep{avsc2024fr}. However, a licence, curriculum or reporting schema needs both, and the two are therefore named separately.

\emph{Prefer a term already in use, and coin only where usage will not support one.} Where two independent sources use a term in the same sense, that term is adopted. A term is not adopted where i) it is \emph{disputed}, different sources using it for different work, ii) it is \emph{too coarse}, one term covering functions the classification separates, or iii) it is established in an adjacent regulated domain with a different meaning.

\section{The Classification}
\label{sec:classification}

\begin{table*}[thpb]
\caption{The five classes and the answers to the three classification questions that define them.}
\label{tab:classes}
\centering
\footnotesize
\renewcommand{\arraystretch}{1}
\begin{tabular}{@{}>{\raggedright\arraybackslash}p{0.15\textwidth}
                  >{\raggedright\arraybackslash}p{0.35\textwidth}
                  >{\raggedright\arraybackslash}p{0.18\textwidth}
                  >{\raggedright\arraybackslash}p{0.18\textwidth}@{}}
\toprule
\textbf{Class} & \textbf{Axis 1: behavioural rule} & \textbf{Axis 2: neighbourhood} & \textbf{Axis 3: interaction protocol} \\
\midrule
M -- Monitoring &
Watches, keeps a current picture of state, and reports or raises alerts. It never changes the fleet operation's state, performs driving, or takes part in a driving decision. &
The fleet, the vehicles, the people in them, or the operating environment &
Observation channels and alert reporting \\
\addlinespace
A -- Advisory &
Examines a situation at the vehicle's request or on evident danger, forms a judgement, and returns a recommendation, an authorisation, or a command. The vehicle plans and executes all motion itself. &
The driving system &
A message addressed to the driving system \\
\addlinespace
C -- Coordination &
Communicates with people on the operation's behalf, by conversational exchange or by signalling. The vehicle is the subject or the medium of the communication and never its recipient. &
Passengers, officers, responders, or other road users &
Conversational exchange or one-way signalling \\
\addlinespace
F -- Fleet Management &
Administers the operation: enables and closes trips, organises the fleet, deploys software, keeps the operation's live records, and can stand down unsafe capabilities. &
The service, the fleet, and the field parties it dispatches &
Administrative systems and records \\
\addlinespace
D -- Driving &
Performs the vehicle's driving task itself, in whole, in part, or within strict limits. Control of the vehicle's motion passes to the human for the duration. &
The vehicle's motion &
A control link carrying steering, speed and trajectory input \\
\bottomrule
\end{tabular}
\end{table*}

This section works one situation through each step of Fig.~\ref{fig:pipeline} and then presents the derived results. Consider situation~11, work-zone navigation: \textit{a work-zone layout (cones, shifted markings, lane closures) conflicts with the \gls{hd} map, and the \gls{ads} requests confirmation of the path.}

\emph{Initiation.} The \gls{ads} triggers the episode when the \gls{hd} map conflicts with the layout it observes.

\emph{Engagement.} This phase is described using the three \gls{abm} questions as three axes of classification.

\textbf{Axis~1 (behavioural rule):} the agent forms and returns a judgement -- confirming the correct path through the zone, adjusting the local plan where needed; the vehicle drives the confirmed path itself.

\textbf{Axis~2 (neighbourhood):} the driving system of a single vehicle.

\textbf{Axis~3 (interaction protocol):} a message addressed to the driving system. 

The temporal mode is triggered and sustained while the vehicle traverses the zone; being a cross-cutting attribute, it plays no part in the grouping.

\emph{Resolution.} The episode ends when the vehicle exits the zone. If advice cannot resolve it, the situation passes to remote driving (situation~22).

The answer triplet is $\langle$forms and returns a judgement, the driving system of a single vehicle, a message addressed to the driving system$\rangle$. The Axis-1 answer places it in an advisory class, which was named only after all situations had been listed, decomposed and grouped. The classes and their definitions can be stated as follows.

\begin{enumerate}
    \item \textbf{Remote Monitoring} (M): The task of watching and maintaining an up-to-date understanding of the vehicle, fleet, or occupant state, and raising alerts if required, performed by the \emph{Remote Monitoring Agent}, who takes no part in a driving decision or its execution.
    \item \textbf{Remote Advisory} (A): The task of examining a situation and returning a recommendation, an authorisation, or a command to the driving system, performed by the \emph{Remote Advisory Agent}; the driving system plans and executes all motion itself.
    \item \textbf{Remote Coordination} (C): The task of communicating with passengers, officers, responders, or other road users, performed by the \emph{Remote Coordination Agent}; the vehicle is the subject or medium of the exchange, never its recipient.
    \item \textbf{Remote Fleet Management} (F): The task of administering the fleet operation, performed by the \emph{Remote Fleet Management Agent}, who opens and closes trips, organises fleet deployments, keeps the operation's live records, deploys software, and can stand down unsafe capabilities.
    \item \textbf{Remote Driving} (D): The task of performing the vehicle's driving task, in whole, in part, or within limits, performed by the \emph{Remote Driving Agent}, who assumes direct control of the vehicle's motion for the required period.
\end{enumerate}

Table~\ref{tab:classes} gives the five classes as generic answers to the three classification questions; classes are also referred to by their letters M, A, C, F and D. Three observations follow from the five class definitions. First, Remote Monitoring is the only class whose agent never acts on the vehicle, the fleet, or the people in it: it is a passive form of remote support, and the situation awareness it maintains is a precondition for the other four classes, as Bogdoll \emph{et al.} also note~\citep{bogdoll2022taxonomy}; \gls{bsi} Flex 1886 recommends it for every class of remote operation~\citep{bsi1886remote}. Second, Remote Advisory, Remote Coordination and Remote Fleet Management share one property: in each, the agent's output -- a judgement, a message, or a record -- is carried out by someone or something else. Only in Remote Driving does the agent's own input become the vehicle's motion. Third, the classes therefore fall into three groups by the nature of the support they provide: i) Monitoring is \emph{passive remote support}, ii) Advisory, Coordination and Fleet Management together form active but indirect \emph{remote assistance}, and iii) Driving is \emph{direct remote control}. This grouping describes how directly the remote agent's output determines the operation.

\subsection{Sub-Classes}
\label{subsec:subclasses}

\begin{table*}[!t]
\caption{Sub-classes, the principle forming each set, and the inventory situations that populate them. Situation numbers refer to the inventory supplied as supplementary material.}
\label{tab:subclasses}
\centering
\footnotesize
\renewcommand{\arraystretch}{1.05}
\begin{tabular}{@{}>{\raggedright\arraybackslash}p{0.15\textwidth}
                  >{\raggedright\arraybackslash}p{0.235\textwidth}
                  >{\raggedright\arraybackslash}p{0.185\textwidth}
                  >{\raggedright\arraybackslash}p{0.30\textwidth}@{}}
\toprule
\textbf{Class} & \textbf{Forming principle} & \textbf{Sub-class} & \textbf{Members$^{\rm a}$ and notes} \\
\midrule
M -- Monitoring & Who is being watched (Axis 2) & Operational Monitoring & 3, 5, 6, 8 -- the machines and the operating environment \\
 & & Occupant Monitoring & 7 -- the people inside the vehicle \\
\addlinespace
A -- Advisory & The form of the agent's output (Axis 1), which is where the class's safety boundary lies &
Recommendation Advisory & 9--15, 17 -- the output informs a decision the vehicle then takes \\
 & & Authorisation and Command Advisory & 23, 24, 25 -- the output is executed by the vehicle without further deliberation \\
\addlinespace
C -- Coordination & Who is being spoken with (Axis 2) & Occupant Coordination & 16, 18 \\
 & & Authority Coordination & 30, 31, 32 -- police and emergency services; 32 is the scene strand of composite incident response \\
 & & Road User Coordination & 27, 28, 29 -- bystanders and people at the scene \\
\addlinespace
F -- Fleet Management & No refinement forms a division & \emph{None} & 1, 2, 34, 35, 36, 38 -- the class is flat; 37 is excluded as out of scope \\
\addlinespace
D -- Driving & How much of the driving task the agent takes (Axis 1) & Full driving & 4, 19, 20, 22 \\
 & & Partial driving & 21 -- part of the task, shared with the automation \\
 & & Bounded driving & 26 -- the complete task under machine-enforced limits of speed, duration and purpose \\
\bottomrule
\end{tabular}
\\[2pt]
{\footnotesize\raggedright $^{\rm a}$Refers to the situation numbers provided in the supplementary material, where each situation is listed with its sources; those not cited elsewhere in the text are cited here~\citep{waymo2020safety, zoox2024people, nissan2019sam, nissan2025driverless, softbank2021boldly, boldly_dispatcher, tier42023remote, npa2024roadtest, road2024eiheiji, shenzhen2022icv}.\par}
\end{table*}

Sub-classes follow the distinctness rule; Table~\ref{tab:subclasses} states the axis that forms each set. Two sub-class boundaries are drawn in the same place by several sources independently. The Class~M split between operational and occupant targets is drawn by \gls{iso}~7856 and by \gls{bsi} Flex 1886, and appears in deployed form in Motional's access permissions, its advisory agents having no access to interior cameras, cabin sensors or in-cabin audio~\citep{iso7856rslsads, bsi1886remote, markey2026responses}. The Class~A split between recommendation and authorisation is drawn by May Mobility, by Wolf \emph{et al.}, by Schwindt \emph{et al.}, and by Bogdoll \emph{et al.} between their levels~4 and~5, the operator suggesting goals at one and authorising a machine-supplied option at the other~\citep{markey2026responses, wolf2025control, schwindt2023will, bogdoll2022taxonomy}.

Where members of a class differ on more than one axis at the sub-class level, the split is formed on the axis whose difference affects qualification, that is, the axis on which a difference would change what a person must be trained, tested or authorised to do. Class~C requires the tie-break. Its members differ both on Axis~2, the neighbourhood addressed, and on Axis~3, the interaction protocol, since a sustained conversation and a one-way signal are different protocols. The split is formed on Axis~2 because the competence required to speak with a police officer, a passenger in distress and a bystander at a scene differs in each case, while sounding a horn and speaking on a phone line call for the same competence. 

Tiering does not form a sub-class, because a tiered agent and an untiered one return the same answer to all three questions; what differs is how demanding the work is and who may perform it, neither of which is an axis answer. Class~F takes no sub-classes: no refinement within it changes what an agent must be authorised to do, and no operator in the evidence base divides Fleet Management work, dispatch and disablement included, between separately named roles; Cummings \emph{et al.} record Waymo splitting its robotaxi dispatch functions across three roles, traditional dispatch, fleet response and rider support, which this classification places in Classes~F, A and~C respectively~\citep{cummings2021concepts}. Class~D is sub-divided by task share and not by continuity (the cut used by the \gls{bast} working group~\citep{gasser2024technical}), because task share decides what the agent must be able to do, and therefore the competence a rating certifies, whereas continuity is the temporal-mode attribute: it records whether a hand-over was foreseeable, not what was handed over. The two cuts are compared situation by situation in supplementary sheet S5.

This classification departs from the \gls{avsc} comparison frame of Table~\ref{tab:names} in two places. It merges customer support, authorities interaction and other road users support into Class~C, with the three retained as sub-classes, because they return the same Axis-1 and Axis-3 answers and differ only on Axis~2. It separates dispatching from remote monitoring more sharply than the enumeration does because the two differ on Axis~1 between describing the operation's state and changing it.

\subsection{Boundary Rules}
\label{subsec:boundaries}

\begin{table*}[thpb]
\caption{The boundary rules separating neighbouring classes, and the inventory situations each rule resolves; the resolution of each situation is given in supplementary sheet S4.}
\label{tab:rules}
\centering
\footnotesize
\renewcommand{\arraystretch}{1}
\begin{tabular}{@{}>{\raggedright\arraybackslash}p{0.005\textwidth}
                  >{\raggedright\arraybackslash}p{0.15\textwidth}
                  >{\raggedright\arraybackslash}p{0.6\textwidth}
                  >{\raggedright\arraybackslash}p{0.155\textwidth}@{}}
\toprule
& \textbf{Boundary} & \textbf{Rule} & \textbf{Inventory situations} \\
\midrule
1 & Monitoring / Advisory &
A Monitoring agent updates a picture of the world and raises alerts, and the work becomes Advisory the moment that output turns into a judgement addressed to a particular vehicle about a particular situation. &
8 \\
\addlinespace
2 & Monitoring / Fleet Management &
A Monitoring agent observes and reports the state of the operation; a Fleet Management agent changes that state -- allocating, authorising, engaging, deploying, recording or disabling. &
5 vs.\ 35; 3 vs.\ 2 \\
\addlinespace
3 & Monitoring / Coordination &
A Monitoring agent watches occupants and may acknowledge contact; the moment the agent enters a sustained two-way exchange to resolve a person's request, the work is Coordination. &
7 vs.\ 16 \\
\addlinespace
4 & Advisory / Driving &
An Advisory agent may recommend, authorise or command; however, the vehicle plans and executes all motion itself. The work becomes remote driving only when steering, speed or trajectory is produced by the human rather than by the vehicle, \emph{for any span of time}. &
11, 23, 25 (Advisory) vs.\ 26 (Driving); in 11 the vehicle executes the confirmed path \\
\addlinespace
5 & Advisory / Coordination &
An Advisory agent's output is addressed to the driving system, whereas a Coordination agent's has a human recipient, and the work is Coordination whenever the recipient is a person, even where the vehicle's equipment is the medium. &
27; horn, lights or external audio addressed to people near the vehicle \\
\addlinespace
6$\dagger$ & Coordination / Fleet Management &
A Coordination agent addresses a person through a conversational or signalling exchange; a Fleet Management agent reaches the service, the fleet and the field parties it dispatches, through administrative systems. Where a case remains open, temporal mode decides it, Coordination running in real time at the level of a scene or a trip. &
33 (C and F run together) \\
\addlinespace
7$\dagger$ & Advisory / Fleet Management &
Both may address the driving system and both may take the form of an authorisation, and the question is therefore what the authorisation is about: if it resolves a specific traffic situation the vehicle has encountered and cannot resolve alone, the work is Advisory; if it changes the vehicle's administrative status in the service, the work is Fleet Management. Where a case remains open, temporal mode decides it, an Advisory act expiring with its episode and a Fleet Management act persisting until separately revoked. &
24 vs. 2 \\
\bottomrule
\end{tabular}
\end{table*}

A rule is written where two classes could be confused in practice: where their Axis-1 answers are conceptually adjacent, or where the grouping step shows two classes sharing Axis-2 territory. That criterion yields the seven rules of Table~\ref{tab:rules}, each reducing the distinction to a single observable question about the engagement phase. Two of them, marked $\dagger$, fall back on temporal mode when the axis comparison leaves a case open. The boundary rules answer a different question from the distinctness rule of Section~\ref{subsec:distinctness}. The distinctness rule operates during the derivation: it compares situations with one another by the number of axes on which they differ, and thereby decides how many classes and sub-classes there are. The boundary rules settle cases that the axis comparison leaves ambiguous or tied: an answer that admits two readings, or a case equally close to two neighbouring classes. They were applied to the inventory situations of Table~\ref{tab:rules} and apply in the same way to any new situation. The distinctness rule therefore forms the classes, and the boundary rules assign a case between classes already formed.

Three of the rules can be checked against the sources. Rule~4 falls in line with i) EU 2022/1426 Art.2(25), the remote intervention operator not driving while the \gls{ads} continues to perform the \gls{ddt}~\citep{eu2022typeapproval}, ii) a European deployment reported by Cornet \emph{et al.}, the supervisor being unable to execute a stop and able only to request that the vehicle stop at the next safe zone, which the \gls{ads} then does where it judges safe~\citep{cornet2024remote}, and iii) the \gls{afgbv}, whose technical supervisor of an autonomous vehicle may approve a manoeuvre or deactivate the vehicle without driving it remotely~\citep{germany2022afgbv}. Rule~7 separates a pair that Parr \emph{et al.} merge under remote management~\citep{parr2024investigating}. Rule~5 departs from the standards and follows deployed practice: \gls{iso}~7856 and J3016 both place conspicuity signalling on the driving side of the line~\citep{iso7856rslsads, sae3016taxonomy}, whereas Zoox assigns externally broadcast messages to its remote operators~\citep{zoox2026leip}.

A further boundary runs around the whole scheme rather than between two classes, and is seen at Class~F. The operator's \gls{sms} contains administrative, non-real-time, safety-relevant work, and the two scope tests place it outside. Supervision of the remote workforce fails both tests, as do hazard analysis, safety-case maintenance, internal audit, change management and rostering. Similarly, fitness for duty, live performance observation and removal from the pool are documented across the Senate corpus (e.g.\ removal from the work assignment pool at Waymo; pre-shift fitness checks and real-time observation by managers at May Mobility)~\citep{markey2026responses} and by the \gls{stvfernlv}~\citep{germany2025stvfernlv}, and are placed outside the scope. Compiling and submitting the operation's records to a regulator fails both tests as well, its object being an episode already closed and its instrument the operator's compliance process. Class~F keeps the live record of the operation, whereas this work acts on the closed record. That is situation~37, held in the inventory and marked excluded; by the axis count alone it sits two axes from every member of Class~F and would qualify as a candidate sixth class, and the scope test is what separates the two readings. Feature-level termination~(38) passes both tests, disabling features on vehicles in service through the same channel as an over-the-air deployment: the \gls{sms} owns the \emph{decision} that a feature be withdrawn, and Class~F acts on it.

\subsection{The Remote Support Interaction Layer and Concurrent Activation}
\label{subsec:rsi}

\begin{table*}[thpb]
\caption{Recurring relations between classes: transfers of work and authority, and the two relations that are not transfers. Each entry is typed by $\langle$origin, destination, whether authority passes$\rangle$; the transfers are described situation by situation in supplementary sheet S4.}
\label{tab:rsi}
\centering
\footnotesize
\renewcommand{\arraystretch}{1}
\setlength{\defaultaddspace}{0.25em}
\begin{tabular}{@{}>{\raggedright\arraybackslash}p{0.065\textwidth}
                  >{\raggedright\arraybackslash}p{0.17\textwidth}
                  >{\raggedright\arraybackslash}p{0.19\textwidth}
                  >{\raggedright\arraybackslash}p{0.3\textwidth}
                  >{\raggedright\arraybackslash}p{0.175\textwidth}@{}}
\toprule
\textbf{Ref} & \textbf{Type} & \textbf{From $\rightarrow$ To} & \textbf{Relation} & \textbf{Inventory situations} \\
\midrule
RSI-01 & Escalation (authority passes) & Advisory $\rightarrow$ Driving; Partial $\rightarrow$ Full driving &
A situation one class cannot resolve is passed to a class or sub-class with more authority, and the problem is passed on along with the authority to act on it. &
9, 11, 12, 14, 15 $\rightarrow$ 22; 25 $\rightarrow$ 26; 21 $\rightarrow$ 22 \\
\addlinespace
RSI-02 & Referral (authority passes for the referred matter) & Coordination $\leftrightarrow$ Advisory; Coordination $\rightarrow$ Driving &
A request that arrived at one class needs another class's work and is passed sideways; the first class may keep its episode open. &
16 $\rightarrow$ A; 28--30 $\rightarrow$ 22 or 25; 31 $\rightarrow$ 22; 23, 25 $\rightarrow$ 29--31; reverse also in Waymo's protocol~\citep{waymo_jaguar} \\
\addlinespace
RSI-03 & Handback (authority passes) & Driving $\rightarrow$ the automation &
Authority taken by a human is returned to the automation once the situation that prompted the handover is resolved. Where no automation is fitted, the episode ends with the vehicle parked or handed to a driver, and no handback occurs. &
4, 19 (where an ADS is fitted), 20, 21, 22, 26 \\
\addlinespace
RSI-04 & Notification (an obligation passes) & Coordination, Monitoring or Fleet Management $\rightarrow$ \acrshort{sms} &
An episode inside the scheme creates an obligation discharged outside it, in the operator's \acrshort{sms}, after which the two proceed independently. This is the scheme's outward edge. &
31, 32 (statutory reporting); 8 (\gls{un} R155 duties~\citep{unece2021cyber155}; occupants~\citep{ban2026human}); 36 (software-update records~\citep{unece2026software156}) \\
\addlinespace
RSI-05 & Gatekeeping (authority withheld until the verdict is returned) & Monitoring $\rightarrow$ Fleet Management; within Fleet Management &
One class produces a verdict that another must have before it may act. &
3 $\rightarrow$ 2; 36 within Class~F~\citep{unece2026software156}; 3 $\rightarrow$ 2 after 36 or 38 (re-entry to service after a failed update or a rescinded termination) \\
\addlinespace
RSI-06 & Co-activation (\emph{not} a transfer) & Coordination $+$ Fleet Management &
A single trigger activates two classes, which then run in parallel. No work moves between them. &
33 \\
\addlinespace
RSI-07 & Watch-to-action (authority passes with the case) & Monitoring $\rightarrow$ Advisory, Coordination or Fleet Management &
A watch or check detects something and passes a concrete case to a class that can act on it. &
5, 6 $\rightarrow$ 11, 15, 17, 1, 35; 7 $\rightarrow$ 16, 18, 31; 8 $\rightarrow$ 17, 23, 36; 3 $\rightarrow$ 1, 35, 16, 18 \\
\addlinespace
RSI-08 & Learning relation (\emph{not} a transfer) & \acrshort{sms} $\rightarrow$ Monitoring and Advisory &
Records of what happened adjust thresholds, training and procedures. This is the scheme's inward edge, the counterpart of RSI-04. No episode changes hands. &
\acrshort{sms} $\rightarrow$ 5, 8, advisory tiering \\
\addlinespace
RSI-09 & Vehicle-initiated request (authority passes) & The automation $\rightarrow$ Advisory, Driving or Coordination &
The automation opens the episode by asking for support or by reporting an event. &
9--15, 17 (advice); 22 (handover); 32 (collision) \\
\addlinespace
RSI-10 & Externally initiated request (authority passes) & People outside $\rightarrow$ Coordination or Advisory &
A person outside the operation opens the episode. &
28--31; 16, 18 (passengers); 23 (passenger stop~\citep{iso22737lsad}) \\
\addlinespace
RSI-11 & Recovery (authority passes) & Advisory or Driving $\rightarrow$ Fleet Management &
An episode that cannot be closed on the road is passed to Fleet Management, which withdraws, recovers or repairs the vehicle; where people must attend the vehicle, this runs through field-support dispatch (33). &
17 $\rightarrow$ F; 4, 20, 22 $\rightarrow$ F; 24, 26 $\rightarrow$ 33 \\
\bottomrule
\end{tabular}
\end{table*}

Classes describe work at rest. The inventory also records, for each situation, where its work originates and where it goes when it cannot be completed in the class that received it. Collected across the inventory, these relations fall into eleven categories of \gls{rsi} relation (RSI-01 to RSI-11), as listed in Table~\ref{tab:rsi}. Two relations are of the same type when they agree on their origin, their destination and whether decision authority passes with the work; an origin or destination may be a class, the automation, people outside the operation, or the operator's \gls{sms}. Nine of the eleven are work transfers on this stated test; RSI-06 and RSI-08 are not, and are labelled accordingly.

Five of the eleven are independently attested: i) RSI-01 by Tesla's description of direct control as the final escalation manoeuvre~\citep{markey2026responses}, matching the expert-workshop recommendation that shared control be used where the assistance concepts offer no solution~\citep{brecht2024evaluation}, ii) RSI-02 by \gls{avsc}-I-04-2023's bidirectional referral and Waymo's own escalation from Remote Assistance to Event Response~\citep{avsc2023ra, waymo_jaguar}, iii) RSI-07 by Wolf \emph{et al.} and \gls{trl} PPR1012's shared account of monitoring becoming assistance on intervention~\citep{wolf2025control, kalaiyarasan2021remote}, iv) RSI-09 by \gls{iso}~7856's two distinct vehicle-initiated signals, matched by Waymo's and Zoox's collision-notification practice~\citep{iso7856rslsads, waymo_jaguar, zoox2026leip}, and v) RSI-06 by the field-support dispatch practice discussed below.

Field-support dispatch~(33) pairs the administrative act of dispatching a field team with coordinative guidance of that team at the vehicle. It is recorded as a concurrent activation, its people-facing strand in Class~C and its administrative strand in Class~F, and the concurrency is carried as RSI-06. It is well attested: Motional describes dispatching field support personnel where a situation cannot be resolved remotely, and Cornet \emph{et al.} report the same practice at a European deployment~\citep{markey2026responses, cornet2024remote}. Situation~33 therefore belongs to two classes, and the classification is a set of classes together with a stated rule for when two of them run at once.

Composite incident response~(32) resolves differently. A collision triggers scene communication with officers and occupants, and simultaneously starts a statutory reporting clock, the \gls{sgo} of the \gls{nhtsa} requiring an initial report within five calendar days~\citep{nhtsa2021standing}. The scene strand is Coordination. The reporting strand fails the scope tests of Section~\ref{subsec:distinctness}, on the same grounds as situation~37. Situation~32 is therefore a Class~C situation that hands an obligation to the operator's \gls{sms} along RSI-04. The simultaneity of the two strands is a staffing matter for the operator and does not affect the classification.

Because a rating (a licence entitlement to perform one class of work; Section~\ref{subsec:app_governance}) attaches to an act, a concurrent activation is either two rated agents working in parallel or one holding both ratings; the interaction record identifies which strand each act belongs to. One person holding several ratings is expected~\citep{sae3016taxonomy, bsi1886remote, wolf2025control, parr2024investigating} and observed: Waymo's Event Response Team spans collision response, law-enforcement contact, regulatory data collection and tow coordination~\citep{markey2026responses}, and a single supervisor at one European pilot handles alerts, manoeuvre authorisation and passenger contact together~\citep{cornet2024remote}.

\subsection{Derivation-Set Coverage}
\label{subsec:coverage}

\begin{table}[thpb]
\caption{Distribution of the inventory across the classes, by the confidence levels of Section~\ref{subsec:evidence}.}
\label{tab:coverage}
\centering
\footnotesize
\renewcommand{\arraystretch}{1.1}
\begin{tabular}{@{}>{\raggedright\arraybackslash}p{0.36\columnwidth}
                  cccc@{}}
\toprule
\textbf{Class} & \textbf{Valid.} & \textbf{Extrap.} & \textbf{Spec.} & \textbf{Total} \\
\midrule
M --- Monitoring          & 4  & 1 & -- & 5 \\
A --- Advisory            & 7  & 4  & -- & 11 \\
C --- Coordination        & 7  & 1  & -- & 8 \\
F --- Fleet Management    & 4  & 2  & -- & 6 \\
D --- Driving             & 4  & 1  & 1  & 6 \\
\addlinespace
Concurrent, C and F       & 1  & -- & -- & 1 \\
\midrule
\textbf{Total}            & \textbf{27} & \textbf{9} & \textbf{1} & \textbf{37} \\
\bottomrule
\end{tabular}
\end{table}

Table~\ref{tab:coverage} distributes the inventory across the classes by confidence level. Situation~33 activates Classes~C and~F together and is counted once; situation~37 is in the inventory, although excluded as out of scope; the totals therefore cover 37 of the 38 situations. Every class draws on both validated and extrapolated situations; Monitoring and Coordination are the best attested. Remote Driving carries the single speculative member, shared partial control of the driving task; its closest research counterpart, shared control, in which the automation checks the remote driver's input and overrides it where unsafe, is ranked first among remote driving concepts by an expert workshop~\citep{brecht2024evaluation}, and no deployment in the evidence base records it.

\subsection{Classifying a New Situation}
\label{subsec:newsituation}

A situation outside the derivation set is classified in six steps, each applying a rule stated above.

\begin{enumerate}
\item \emph{Scope.} The situation is in scope if i) the agent is human (Section~\ref{subsec:scope}), ii) the work belongs to a commercial passenger-fleet operation, at any level of driving automation (Section~\ref{subsec:scope}), iii) the agent is remote in the perceptual sense, relying on external aids to perceive the driving environment (Section~\ref{subsec:scope_remote}), and iv) its object is the operation as it runs and its instrument one of the systems that run the service (Section~\ref{subsec:distinctness}). A situation failing any of these is excluded.
\item \emph{Phases.} The situation is decomposed into initiation, engagement and resolution (Section~\ref{subsec:steps}).
\item \emph{Axes.} The three questions are answered at engagement; temporal mode and tiering are recorded as attributes.
\item \emph{Comparison.} The answers are compared with the class definitions of Table~\ref{tab:classes}. A situation matching a class on all three axes belongs to it. One differing on a single axis belongs to that class, and forms a new sub-class only where the difference changes what an agent must be trained, tested or authorised to do (Section~\ref{subsec:subclasses}). A situation differing from every class on two or more axes falls outside the scheme; where more than one source documents it, a further class is required (Table~\ref{tab:axes}).
\item \emph{Boundaries.} Where an answer admits two readings, or the situation is equally close to two neighbouring classes, the boundary rule for that pair decides (Table~\ref{tab:rules}).
\item \emph{Relations.} The initiation and resolution phases are matched to the relations of Table~\ref{tab:rsi} by origin, destination and whether authority passes; a transfer matching none is a new relation type.
\end{enumerate}

\section{The Nomenclature}
\label{sec:nomenclature}

Having derived the classes, this section names them under the rules of Section~\ref{subsec:naming}, and maps them onto existing usage. Each class's function name and agent role name are given together in Figure~\ref{fig:summary}, separately named for the reason stated in Section~\ref{subsec:naming}. A person may hold more than one rating (Section~\ref{subsec:rsi}), and an operator may combine ratings in a single post, for example Advisory and Driving. No combined agent name is coined for such a person: a name such as \emph{remote advisory and driving agent} would denote work in two classes, which the fourth naming rule rejects as too coarse (Section~\ref{subsec:naming}). The person is named by the umbrella term of Section~\ref{subsec:scope_remote}, \emph{remote support agent}, together with the ratings held, for example a remote support agent rated A and D. In each act the person performs as the agent of that act's class, and a change of class within one person, such as advice escalating to remote driving, is recorded as the corresponding relation of Table~\ref{tab:rsi}, as it would be between two agents.

\subsection{Mapping to Existing Usage}
\label{subsec:mapping}

Every term recorded in Table~\ref{tab:names} was tested against the classification. Most translate to a single class, given by its letter in Table~\ref{tab:names}, and the classification supplies a definition and a boundary rule that the source did not. The header letters of Table~\ref{tab:names} also show where the classification departs from the \gls{avsc} frame: three \gls{avsc} functions merge into Class~C as its sub-classes, and dispatching becomes Class~F. The terms of Table~\ref{tab:mapping} cannot be mapped onto a single class. \emph{Fleet operator}, \emph{dispatcher} and \emph{remote operator} each denote work in two or more classes. In California's 2019 regulations, for instance, \emph{remote operator} denotes work in all five classes: the same licensed person engages the vehicle, monitors it, communicates with occupants, may cause the vehicle to achieve a minimal risk condition, and may perform the \gls{ddt}~\citep{california2019california}; the 2026 revision replaced the term with \emph{remote assistant} and \emph{remote driver}, each confined to a single class, and gathered the remaining work under \emph{remote operations support}, which still spans four~\citep{california2026av}. A requirement written against such a term, a curriculum written for it, or a result reported about it therefore applies to an unspecified subset of the work. For these terms the classification provides a decomposition rather than a substitute: the classes that a term spans are identified, and each can then be named, required, taught and reported separately.

\begin{table}[thpb]
\caption{Existing terms that span more than one class of the classification. Terms that translate to a single class are marked by class letter in Table~\ref{tab:names}.}
\label{tab:mapping}
\centering
\footnotesize
\renewcommand{\arraystretch}{1.1}
\setlength{\tabcolsep}{2.5pt}
\begin{tabular}{@{}>{\raggedright\arraybackslash}p{0.27\columnwidth}>{\raggedright\arraybackslash}p{0.50\columnwidth}ccccc@{}}
\toprule
\textbf{Existing term} & \textbf{Source} & \textbf{M} & \textbf{A} & \textbf{C} & \textbf{F} & \textbf{D} \\
\midrule
Remote operator & \gls{bsi} Flex 1890~\citep{bsi1890cam} & \textbullet & \textbullet & \textbullet & \cNone & \textbullet \\
Remote operations support & California 13 \acrshort{ccr} 227.02(vv)~\citep{california2026av} & \cNone & \textbullet & \textbullet & \textbullet & \textbullet \\
Remote operator & \acrshort{avsc}-I-04-2023 3.13~\citep{avsc2023ra} & \cNone & \textbullet & \textbullet & \cNone & \textbullet \\
Remote operator & Zoox Law Enforcement Interaction Plan~\citep{zoox2026leip} & \textbullet & \textbullet & \textbullet & \textbullet & \cNone \\
Remote Assistance & Cruise, in a filing to the \gls{cpuc}~\citep{cruise2024settlement} & \textbullet & \cNone & \textbullet & \cNone & \cNone \\
Fleet operator & \acrshort{avsc}-I-01-2024~\citep{avsc2024fr} & \cNone & \cNone & \textbullet & \textbullet & \cNone \\
Dispatcher & \acrshort{iso}~22737~\citep{iso22737lsad} & \cNone & \textbullet & \cNone & \textbullet & \cNone \\
Remote management & Bogdoll \emph{et al.}~\citeyearpar{bogdoll2022taxonomy} & \cNone & \cNone & \textbullet & \textbullet & \cNone \\
Remote management & Parr \emph{et al.}~\citeyearpar{parr2024investigating} & \cNone & \textbullet & \cNone & \textbullet & \cNone \\
Remote management & \acrshort{hfirads}~\citep{hfirads2020} & \cNone & \textbullet & \cNone & \cNone & \textbullet \\
Remote management & Mutzenich \emph{et al.}~\citeyearpar{mutzenich2021updating} & \textbullet & \textbullet & \cNone & \textbullet & \cNone \\
Remote assistance & \acrshort{hfirads}~\citep{hfirads2020} & \textbullet & \cNone & \textbullet & \cNone & \cNone \\
Remote safety officer & China Ministry of Transport guidelines \S VI; Wuhan regulations~\citep{mot2023guidelines, wuhan2024icv} & \textbullet & \cNone & \cNone & \cNone & \textbullet \\
Platform safety monitoring personnel & Beijing regulations, Art.~37~\citep{beijing2024av} & \textbullet & \cNone & \textbullet & \cNone & \textbullet \\
No-user-in-charge operator\textsuperscript{a} & \acrshort{uk} Automated Vehicles Act 2024~\citep{uk2024avact} & \textbullet & \textbullet & \textbullet & \textbullet & \cNone \\
\bottomrule
\end{tabular}
\\[2pt]
{\footnotesize\raggedright $^{\rm a}$ An organisation, not an agent; the licence does not distinguish which class discharges the oversight duty.\par}
\end{table}

\subsection{Terms Not Adopted}
\label{subsec:notadopted}

Four terms in current use are not adopted for any class. \emph{Teleoperation} is \emph{disputed}: it is used both for remote driving and for remote advisory, and \gls{avsc}-I-04-2023 declines it for the same reason~\citep{avsc2023ra}. \emph{Remote operator} is \emph{too coarse}, meaning four classes in \gls{bsi} Flex 1890, three in \gls{avsc}-I-04-2023, four in the Zoox law enforcement interaction plan and five in California's 2019 regulations~\citep{bsi1890cam, avsc2023ra, zoox2026leip, california2019california}; nor is it retained as a collective term, since \emph{remote support agent} carries that sense without the ambiguity. \emph{Fleet operations} is not used as a role name, because J3016 defines it as a set of functions rather than a role~\citep{sae3016taxonomy}. \emph{Remote assistance} is both \emph{too coarse} and \emph{disputed}, despite being one of the three converged terms of Section~\ref{subsec:litsummary}. Sources apply it to different combinations of classes: J3016 to Advisory~\citep{sae3016taxonomy}, Parr \emph{et al.} to Coordination~\citep{parr2024investigating}, \gls{bsi} Flex 1887 to Advisory and Coordination~\citep{bsi1887hf}, and \gls{hfirads} and Cruise to Monitoring and Coordination~\citep{hfirads2020, cruise2024settlement}. It is therefore not adopted as the name of any class. It could, however, serve as a collective term for the three classes that act through a second actor (Advisory, Coordination and Fleet Management) since most of these senses already fall within that group. Used this way, the term would exclude Monitoring and extend to Fleet Management, which no current sense covers. Its boundary would then follow a single stated criterion rather than differing from source to source: every act it names can affect the vehicle's course only indirectly, through a second actor -- the property that groups these three classes in Section~\ref{sec:classification}.

\section{Illustrative Applications}
\label{sec:applications}

One application is worked for each of the four readers named in Section~\ref{subsec:contribution}: a regulator, a training provider, an engineer and a researcher. Each shows what the taxonomy makes specifiable.

\subsection{Governance: licence with ratings}
\label{subsec:app_governance}

\begin{table*}[thpb]
\centering
\footnotesize
\caption{A licence with ratings, based on the two-level structure of the ATC licence.}
\label{tab:licence}
\begin{tabularx}{\textwidth}{@{} l X @{}}
\toprule
\textbf{Element} & \textbf{What it covers} \\
\midrule
Common core &
Workstation operation and login; latency, its causes and its compensation; the communication interface and video transmission; sensor information, virtuality and presence; workload, situation awareness and fatigue; the agent's own fitness for duty. Held by every rated agent. \\
\addlinespace
Licence-level conditions &
Siting within the regulating jurisdiction; periodic re-verification, with a prohibition on deployment after a failure; a medical standard to the passenger-transport level; a valid driving licence and a clean driving record, matching what Waymo already requires of its advisory agents \citep{markey2026responses}, and what the \gls{afgbv} requires of the technical supervisor~\citep{germany2022afgbv}. \\
\midrule
\multicolumn{2}{@{}>{\raggedright\arraybackslash}p{\textwidth}@{}}{\textit{-- the two rows above are common to every licence-holder; the ratings below attach to specific acts, and an agent may hold one, several, or all five --}} \\
\midrule
Rating M, monitoring &
Sustained vigilance; alert thresholds and their tuning; what may and may not be reported onward. Endorsements: operational, occupant. \\
\addlinespace
Rating A, advisory &
Interpretation of degraded sensor returns; the limits of the agent's authority; the distinction between recommending and authorising. Endorsements: recommendation, authorisation and command. \\
\addlinespace
Rating C, coordination &
Communication with occupants, other road users and the police; the safety and comfort of each, taught through perspective-taking; traffic law of the operating jurisdiction; passenger assistance and de-escalation. Endorsements: occupant, authority, road user. \\
\addlinespace
Rating F, fleet management &
Service state and its records; deployment preconditions; software deployment and rollback; disablement and its rescission. No endorsements: Class~F is flat. \\
\addlinespace
Rating D, remote driving &
The driving-task content of the StVFernLV syllabus, with its ratio, speed and latency conditions. Endorsements: full, partial, bounded. \\
\bottomrule
\end{tabularx}
\end{table*}

The \gls{stvfernlv} is the most complete qualification rule in the evidence base, and each of its provisions is written for Class~D~\citep{germany2025stvfernlv}. Its eleven training items (\S\,10(2)) are largely class-independent: i) items 3--8 (legal basis and procedure, workstation, latency, communication interface, sensor presentation, workload and situation awareness) apply to every class, ii) items 1, 2 and 9 (the safety of other road users and occupants, and communication with them and the police) are Class~C content, and iii) only items 10 and 11 (driving in different environments, and vehicle safety checks) are specific to driving. The driving-specific operating conditions lie outside the syllabus: one vehicle at a time (\S\,12(2)), a speed limit of 80~km/h and a latency ceiling of 0.2~s (Annex~1). A licence scoped only to remote driving therefore teaches coordination skills it never names or certifies, while anyone doing a different class of work in the very same control room is covered by no licence requirement under it. Some rules also qualify work of another class: i) the technical supervisor under the \gls{afgbv}, whose approval of a manoeuvre is Class~A work, must hold an engineering qualification, the manufacturer's vehicle training and a driving licence~\citep{germany2022afgbv}, ii) California's remote assistant, also Class~A, must be trained and certified for each type of request assigned and hold a driving licence~\citep{california2026av}, and iii) Japan's supervisor of specified automated operation, whose work is Class~M, must be designated from persons meeting prescribed aptitude requirements and trained by the operator~\citep{japan1960rta}.

Table~\ref{tab:licence} shows what a licence would look like if it were built to match all five classes instead of just one, using the two-level structure of ATC licensing as the model. We start from the StVFernLV's own content and sort it by class: i) its class-independent items become a common core, held by every licence-holder no matter which class they work in, ii) its three people-facing items become the coordination rating (Rating C), and iii) its vehicle ratio, speed cap and latency ceiling become the driving rating (Rating D). That leaves the three ratings -- monitoring, advisory and fleet management (Ratings~M, A and~F) -- which the StVFernLV never addresses at all. Therefore, this classification is what makes them specifiable as ratings. Separate from all five ratings, a small set of conditions attaches to the person rather than to any one task: where they are based, their periodic re-verification, their medical standard, and their driving record. These sit alongside the common core, not inside any rating. A person may hold one rating, several, or all five, and the licence-level conditions apply to them regardless of which ratings they hold.

\subsection{Workforce: training descriptors and an occupational entry}
\label{subsec:app_workforce}

The ratings of Table~\ref{tab:licence} are also the units a training provider would write against, and an existing training duty shows what their absence costs. The operational authorisation issued to Zoox by \gls{nhtsa} requires that remote assistants and fleet operations personnel be trained and regularly monitored~\citep{nhtsa2026operational}. It names two groups. The same operator's own materials describe four roles, spanning Classes~M, A, C and~F~\citep{markey2026responses, zoox2026part555, zoox2026leip}. The duty is therefore written against two names for work in four classes, and NHTSA defines its content only by reference to Zoox’s application and supplemental materials, beyond a general requirement for passenger-safety and emergency-response training.

One feature distinguishes a Class~C curriculum from the rest. Competence in coordination is a property of the exchange rather than of the agent alone, and the curriculum therefore has an outward-facing half, addressed to the officers and responders who will meet the vehicle. Waymo and Zoox already publish material for that purpose~\citep{waymo_jaguar, zoox2026leip}, and \gls{avsc}-I-01-2024 recommends that operators produce it in collaboration with responder organisations~\citep{avsc2024fr}. 

A further factor, which lies outside the classification, determines whether a rating can be enforced. In Cruise's \gls{cpuc} settlement, the remote assistance personnel who observed the incident were contractors, and the investigation recommends that incident-response investigators be employees rather than contractors, in order that oversight, training and accountability are properly held~\citep{cruise2024settlement}. Therefore, a rating only states what a person must be trained to do; the employment terms determine how it is enforced.

Currently, no general occupational catalogue contains an entry that would capture remote support work in the automotive domain~\citep{bls2018standard, ilo2008international}. The closest existing analogue is in maritime: the \gls{uk} \gls{mca} has published role and function descriptors for remote operators of vessels~\citep{mca2025remote}.

\subsection{Engineering: recording schemas and link budgets}
\label{subsec:app_engineering}

The \gls{un} \gls{gtr} on Automated Driving Systems requires the data storage system to record \emph{remote intervention in a tactical function} as a time-stamped element~\citep{unece2026global}. Because the regulation names remote intervention but defines no remote function other than termination, two compliant manufacturers may produce logs that cannot be compared: one may record every advisory exchange, another only those that altered the vehicle's path. The proposed classification supplies the missing field: each record of remote involvement carries the class of the act, its sub-class, and, for a transfer, its relation from Table~\ref{tab:rsi}. Transfers mark where authority changes hands; therefore, an escalation from Class~A to Class~D (RSI-01) and the subsequent handback (RSI-03) are the first events an investigation may examine.

The grouping of the classes in Section~\ref{sec:classification} further identifies the causal path through which a recorded act can affect the vehicle's course. A Monitoring act reaches it only through an alert; therefore, its contribution lies in whether and when the alert was raised. An Advisory, Coordination or Fleet Management act reaches it through a second actor -- the automated driving system, a person, or a fleet system -- and the analysis therefore covers both the remote judgement and the decision to act on it. A Driving act is itself the vehicle's motion. The class of each act therefore indicates where in the chain of events an investigation begins.

The incident that opens this paper follows the second path. The automated driving system asked a remote human whether the school bus had active signals, a vehicle-initiated request (RSI-09) opening a Class~A episode; the human returned a judgement and the system proceeded on it, which places the episode in the Recommendation Advisory sub-class~\citep{ntsbHWY26FH007}. A record of class, sub-class and relation states what judgement was asked of the remote human and what authority it carried, and directs the analysis to both that judgement and the system's acceptance of it.

Link budgets (the delay and reliability allowed for the communication link) show the same gap. Among binding instruments, the \gls{stvfernlv} sets a numerical latency ceiling for Class~D alone~\citep{germany2025stvfernlv}. \gls{iso}~7856 already sets a separate communication-performance figure for monitoring, assistance and driving, although only for low-speed automated driving systems~\citep{iso7856rslsads}, while \gls{hfirads} and \gls{trl} PPR1012 differentiate the performance expectations of the classes without stating figures~\citep{hfirads2020, kalaiyarasan2021remote}. California requires a manufacturer to state the average and maximum latency between the vehicle and the remote assistant; however, it sets no ceiling and fixes a figure only for Class~C, calls from emergency response officials having to be answered within 30 seconds~\citep{california2026av}. Operators publish figures in different quantities, indicating that each class requires a separate budget for latency, persistence, alert-to-action time, or a statutory deadline: Waymo gives an advisory latency in milliseconds~\citep{markey2026responses}, and Zoox gives a post-crash persistence of about five minutes for powered door operation~\citep{zoox2026leip}.

\subsection{Evidence: giving a result a class address}
\label{subsec:app_evidence}

Empirical results about remote support cannot be compared across studies or operators, because the reporting categories in use do not distinguish one remote function from another~\citep{nhtsa2026operational, nhtsa2025information, scanlon2025rave}; California's immobilization report is the one partial exception, separating a move commanded by a remote assistant from one driven by a remote driver, and only for immobilizations~\citep{california2026av}. The RAVE checklist, for instance, requires only that a human operator's presence be reported, with nothing further about what they did~\citep{scanlon2025rave}. A class address resolves this: a study reporting an intervention rate states the class counted, a study reporting workload or situation awareness states the class its participants performed, and a reporting duty separates remote input by class, as the StVFernLV's logging annex (Annex~3) already separates a remote event from an onboard takeover~\citep{germany2025stvfernlv}. None of this requires new data collection, only that an existing field be qualified~\citep{young2026data}, and it would make gaps in disclosure identifiable by class.

\section{Discussion}
\label{sec:discussion}

\subsection{What Counts as Remote}
\label{subsec:disc_los}

The perceptual definition adopted in Section~\ref{subsec:scope_remote} also settles the depot case, in which a person can see the vehicle while depending on cameras to see the path ahead; such a person relies on external aids and is therefore remote, as \gls{bsi} Flex 1886 notes explicitly~\citep{bsi1886remote}. Under this definition, hand-held operation of a stopped vehicle from the roadside fails the scope step of Section~\ref{subsec:newsituation} since the agent is perceiving the vehicle directly. Adopting a different definition would leave the classification intact. Under the control-access definition of remote, hand-held operation of a stopped vehicle from the roadside is remote
driving~\citep{sae3016taxonomy, nhtsa2026operational}; applying the procedure of Section~\ref{subsec:newsituation} under that definition, the activity passes the scope step, keeps the same Class~D answers on Axis~1 and Axis~2 and differs on Axis~3 alone, and would therefore enter as a fourth sub-class of Class~D.

\subsection{Limitations}
\label{subsec:disc_validity}

The derivation has six limitations. The first is the sampling frame: the operators documented in most detail are those under the most regulatory pressure, and the least attested classes in Table~\ref{tab:coverage} are Advisory, Fleet Management and Remote Driving, the last of which four of the five Senate-corpus operators state they do not perform~\citep{markey2026responses}, although Vay operates it as its primary mode~\citep{vay2024remote}. The inventory is therefore not exhaustive: its 38 situations are those documented in the evidence base, and situations that arose before the closing date but are undocumented, or documented only outside the evidence base, may be missing from it. The second is that every situation was characterised by a small group of analysts who knew the \gls{avsc} comparison frame before answering the axes. The third is that the falsification criterion has been stated, although not yet exercised: every situation in the inventory, and every relation in Table~\ref{tab:rsi}, is accommodated by construction. The fourth is that the five-class result depends on two scope decisions, the exclusion of workforce supervision and of regulatory reporting (Section~\ref{subsec:boundaries}); drawing either line differently would add a sixth class. The fifth is that operator practice is known only as operators report it: disclosures, plans and protocols state what an operator says it does, and none of the work was observed directly. The sixth is the closing date: the instruments in the evidence base are recent and still changing, the \gls{stvfernlv} having entered into force in December 2025, California's regulations having been revised in April 2026, and the \gls{gtr} on Automated Driving Systems having been adopted in June 2026; later instruments may therefore document situations that the inventory lacks; such situations enter through the procedure of Section~\ref{subsec:newsituation}, and the falsification criterion decides whether they extend the scheme.

\subsection{Future Work}
\label{subsec:futurework}

Two evaluations can be performed in future in order to establish the comprehensibility and utility of the taxonomy. Raters unfamiliar with the derivation would classify a held-out set using only the class definitions and boundary rules, with inter-rater agreement and an interval estimate reported~\citep{krippendorff2004reliability}. A second evaluation would compare this taxonomy with the schemes in Table~\ref{tab:names} using common competency questions~\citep{gruninger1995methodology}. 

Extension to goods, delivery, maritime, rail and unmanned-aviation operations should retain the method while re-deriving the inventory, sub-classes and boundaries for each domain. Finally, the three axes currently take answers expressed in prose. Fixing a set of admissible values on each, as Pasichnyk and Doshchenko do for unmanned ground vehicles~\citep{pasichnyk2025ugv}, would make the distinctness rule decidable, the boundary rules becoming the definitions of the admissible values, and turn the classification into a machine-readable ontology of remote support, against which recording schemas could be validated, coverage could be computed over a scenario library, and a machine agent's class could be determined. Case-based reasoning illustrates one route towards such a machine agent. \citet{gontscharow2025towards} store the waypoint interventions that remote operators have already given, each with the situation that prompted it; when a vehicle later requests help, the most similar stored case is retrieved and its waypoints are proposed to a remote operator, who validates them before they reach the vehicle. A solution found once by one operator thus becomes available to every vehicle in the fleet. The system and the remote support agent then share a single Advisory act, the system proposing and the human validating; with admissible axis values, each part could be classified and recorded separately, and the case base could be indexed by class and sub-class rather than by scene features alone.

\section{Conclusion}
\label{sec:conclusion}

Remote humans supporting automated passenger fleets perform work that no shared vocabulary names or bounds consistently. This paper addresses that gap by deriving a five-class functional taxonomy. RQ1 is answered by five classes of remote support function, with sub-classes formed by a stated principle, derived from three questions declared before the analysis that make no reference to the vehicle or its level of automation. RQ2 is answered by the inventory: all 37 in-scope situations are accommodated, the remaining situation being excluded by the scoping rule rather than left unclassified, and work and decision authority pass between classes along eleven recorded relations (Table~\ref{tab:rsi}): nine are transfers, in which work, an obligation or decision authority moves from its origin to its destination, whether a class, the automation, people outside the operation or the operator's safety management system, and two, co-activation and learning, are not. In doing so, the classification addresses the five gaps of Section~\ref{subsec:litsummary}: i) it adopts a stated definition of remote and shows that the classes survive under another (Section~\ref{subsec:disc_los}), ii) its paired nomenclature gives every class a function name and an agent role name, including the work of the four \gls{avsc} functions that existing usage names inconsistently, iii) the class letters of Table~\ref{tab:names} and the multi-class terms of Table~\ref{tab:mapping} give every existing term a class address, iv) its questions are independent of the driving task, and v) its scoping, distinctness and falsification rules, with the seven boundary rules and the interaction layer, make the derivation reproducible. The result gives a regulator a licence with ratings, a training provider a curriculum, an engineer a recording schema that gives an investigator the causal path of each remote act, and a researcher a reporting convention that gives a result a class address. Because the derivation is declared, it is reproducible on a different evidence base, transport mode, or machine agent, and its comprehensibility and utility can be tested by the evaluations proposed in Section~\ref{subsec:futurework}.

\section*{Acknowledgements}
The work presented in this paper has been carried out in part under the UKRI Future Leaders Fellowship (Grant MR/S035176/1). The authors would like to thank the WMG centre of HVM Catapult and WMG, University of Warwick, UK, for providing the necessary infrastructure for conducting this study. WMG hosts one of the seven centres that together comprise the High Value Manufacturing Catapult in the UK.

\section*{Data availability}
The situation inventory, phase decomposition, axis characterisation and interaction records underlying this study are provided as the ancillary file \texttt{Supplementary\_material.xlsx} accompanying this arXiv record.

\section*{Declaration of generative AI and AI-assisted technologies in the manuscript preparation process}
During the preparation of this work the authors used Claude (Anthropic) to check the consistency of the manuscript with its supplementary material, verify references, draft wording for selected passages and format the manuscript for submission, and Gemini (Google) to assist targeted searches for standards, binding instruments and operator disclosures. After using these tools, the authors reviewed and edited the content as needed and take full responsibility for the content of the published article.

\printnoidxglossaries

\bibliographystyle{elsarticle-harv}
\bibliography{rs}

\end{document}